\pdfoutput=1
\documentclass[11pt,a4paper]{article}

\usepackage[utf8]{inputenc}
\usepackage[T1]{fontenc}
\usepackage{lmodern}
\usepackage[margin=2.5cm]{geometry}
\usepackage{amsmath,amssymb}
\usepackage{graphicx}
\usepackage{booktabs}
\usepackage{caption}
\usepackage{subcaption}
\usepackage{verbatim}
\usepackage{multirow}
\usepackage{wrapfig}
\usepackage{placeins}
\usepackage{lineno}
\usepackage{xspace}
\usepackage{etoolbox}
\usepackage{authblk}
\usepackage{fontawesome5}

\DeclareRobustCommand\corr{\faEnvelope[regular]}
\usepackage[authoryear]{natbib}
\usepackage{xcolor}
\usepackage[colorlinks=true,linkcolor=blue!60!black,citecolor=blue!60!black,urlcolor=blue!60!black]{hyperref}
\usepackage[nameinlink,capitalise]{cleveref}

\def\tsc#1{\csdef{#1}{\textsc{\lowercase{#1}}\xspace}}
\tsc{WGM}
\tsc{QE}

\newcommand{\radunit}{mW\,(m$^{2}$\,sr\,cm$^{-1}$)$^{-1}$}
\newcommand{\namemodel}{{IRRADIA}\xspace}

\title{%
  \rule{\linewidth}{1.5pt}\\[0.8em]
  \textsc{IRRADIA: an attention-based neural emulation of infrared radiative transfer model for hyperspectral sensors}\\[0.1em]
  \rule{\linewidth}{1.5pt}}
\hypersetup{pdftitle={IRRADIA: an Attention-based Neural emulation of Infrared Radiative Transfer Model for hyperspectral sensors}}

\author[1,\corr]{Simone Raciti}
\author[1]{Michele Martinazzo}
\author[1]{Giovanni De~Cillis}
\author[2]{Alberto Ortolani}
\author[2]{Cristina Sgattoni}
\author[3]{Stefano Della~Fera}
\author[1]{Tiziano Maestri}
\author[4]{Guido Masiello}
\author[1,5]{Alberto Carrassi}

\affil[1]{Department of Physics ``Augusto Righi'', University of Bologna, Viale Carlo Berti Pichat 6/2, 40127 Bologna (BO), Italy}
\affil[2]{National Research Council of Italy, Institute of BioEconomy, Via Madonna del Piano 10, 50019 Sesto Fiorentino (FI), Italy}
\affil[3]{National Research Council of Italy, Applied Physics Institute ``Nello Carrara'', Via Madonna del Piano 10, 50019 Sesto Fiorentino (FI), Italy}
\affil[4]{Department of Engineering, University of Basilicata, Via dell'Ateneo Lucano 10, 85100 Potenza (PZ), Italy}
\affil[5]{Department of Meteorology, University of Reading, Brian Hoskins Building, Whiteknights, Reading RG6 6ET, United Kingdom}

\affil[{}\corr]{Corresponding author: \protect\href{mailto:simone.raciti2@unibo.it}{simone.raciti2@unibo.it};
  ORCID: \protect\href{https://orcid.org/0009-0008-9643-6840}{0009-0008-9643-6840}}

\date{}
\begin{document}

\maketitle

\begin{abstract}
Neural emulators of radiative transfer are attractive observation operators for data assimilation because they are non-linear, fast and automatically differentiable. We propose IRRADIA, a deep-learning emulator of Radiative Transfer Model (RTM) that encodes the atmospheric state into a physically consistent latent representation, built by combining an MLP and an LSTM, from which the radiance spectrum is generated. The MLP encodes the surface variables and initialises an LSTM, which then processes the vertical profiles. A cross-attention mechanism finally links this latent representation with the spectral channels. The loss function is augmented with a Spectral Angle Mapper (SAM) term that constrains spectral shape, which we show to be instrumental in high-dimensional spectral spaces. We test IRRADIA on all-sky top-of-atmosphere radiances over 100--1\,600~$\mathrm{cm^{-1}}$ (4\,167 channels) simulated by RTM $\sigma$-FORUM, in the context of ESA's FORUM mission. The SAM term roughly halves the error spread in every band; 90\% of test errors fall within instrument noise, and a full spectrum takes $\approx 0.3$~ms. Attention proves essential for reproducing the reference Jacobians, which emerge without explicit supervision. The design transfers directly to other hyperspectral infrared sounders.
\end{abstract}

\noindent\textbf{Keywords:} Deep Learning Emulator; Radiative Transfer Model; Attention Mechanism; Spectral Angle Mapper; FORUM space mission

\section{Introduction}
\label{sec:intro}
The ever-increasing volume of observations from Earth-orbiting satellites has made satellite data assimilation (DA) a key driver of progress in numerical weather prediction \citep{Bauer2015QuietRevolution,de2022perspective}. In this context, the observation operator plays a crucial role, connecting the model state to the observed quantities by mapping the atmospheric state into observation space. For satellite radiances, this operator is a radiative-transfer model (RTM), outputing radiances from atmospheric profiles. RTMs are nonlinear and their computational cost, although nowdays substantially lighter, is still very high, particularly when applied to all-sky conditions ({\it e.g.} even in the presence of clouds) and/or when the process involves many spectral channels simultaneously. In operational DA the observation operator must be evaluated a large number of times within
the assimilation cycles, and the computational burden of
RTMs could become prohibitive. For this reason, several strategies have been developed to mitigate
it, ranging from regression-based fast models to spectral-compression
techniques. A well-established and classical strategy to speed up hyperspectral radiative-transfer
calculations is offered by fast models based on Principal Component Analysis (PCA), such as Principal Component-based Radiative Transfer Model (PCRTM) \citep{liu2016pcrtmsolar} and the PCA-based version of Radiative Transfer for TOVs (RTTOV) \citep{matricardi2010pcrttov}, which perform the radiative-transfer computation in a reduced spectral space rather than channel by channel. PCA-based models are considered ultra-fast, achieving typical execution times of the order of $10^{-2}$~s per single simulation. In recent years a wide range of Deep Learning (DL) techniques have been investigated to improve the computational efficiency of Radiative Transfer (RT) calculations.
RT is an inherently nonlinear problem: the exponential attenuation described by the Beer--Lambert law, the complex spectral structure of gaseous absorption, and the coupling between multiple scattering, clouds, aerosols and surface properties produce highly nonlinear relationships between the atmospheric state and the resulting radiative quantities. Linear or shallow machine learning approaches struggle to capture such patterns, often requiring extensive feature engineering or failing to generalize beyond the training conditions. 

On the other hand, deep learning is capable to efficiently learn the complex non-linear relationships underlying the data, while providing extremely fast inference once trained. RTMs are involved both in the forward problem, {\it i.e.}\ simulating radiances from a given atmospheric state, as required for instance in data assimilation (DA), and in the inverse problem, {\it i.e.}\ the retrieval of the atmospheric state from the observed radiances. For the latter, deep learning is increasingly being applied through latent twins, which work on learned latent representations of the atmospheric state and of the observations~\citep{sgattoni2026latent, Martinazzo2026latent}. For the forward problem, the natural approach of these implementations to RTM was to replace the optical property of gases computation, such as look-up tables, to predict few radiance channels for data assimilation purposes in the microwave (MW) band~\citep{Ukkonen2020RRTMGP_NN, Veerman2021OpticalPropertiesNN}. The same paradigm underlies the work of \cite{weber2025}, who used it to speed up 3D radiative transfer calculations with complex geometrical approximations of clouds, while \cite{Scheck2021VisibleNNAdjoint} and \cite{Baur2023SyntheticNIR} emulated reflectances in the visible and near-infrared, respectively. Beyond the emulation of individual RTM components, end-to-end emulation of the top-of-atmosphere radiance is currently object of a number of studies, especially in the MW spectral range. For example, \citep{Liang2023MLOperator} investigated the role of a simple Neural Network (NN) used as observation operator in satellite DA experiments, and \citep{Li2024AllSkyMW} that developed a complex architecture, that inspired the one here presented, to emulate RTM for all-sky atmospheres. Besides purely data-driven approach, an alternative to emulate physics of radiation is presented by Physics-Informed Neural Network (PINN) \citep{Raissi2019PINN}, in which the radiative transfer equation is directly embedded in the training loss \citep{Zucker2025PINN_RTE}. However, even without explicitly enforcing physics-based constraints during training, appropriate architectural choices can already provide a physically motivated inductive bias, helping reduce overfitting while preserving sufficient expressiveness. In particular, recurrent neural networks (RNNs) such as Long Short-Term Memory (LSTM) networks \citep{hochreiter1997long}, have proved to be well suited to radiative transfer emulation because their sequential structure naturally represents interactions across atmospheric layers \citep{Ukkonen2022MLRadiativeTransfer, Li2024AllSkyMW}. Their physical consistency is further supported by \cite{Hafner2025}, who used Shapley values to obtain interpretable attributions of the network output (heating rates of the radiation module of the Icosahedral Nonhydrostatic's Atmospheric model, ICON) to individual features and vertical levels. This architectural choice was previously proven to be suitable in MW and visible ranges, but with this work we confirm that for the Infrared (IR) spectral range.

Since IR radiances are highly sensitive to atmospheric temperature and water vapor, they are widely exploited in operational DA \citep{Geer2019AllSkyIR}. Cloud contamination, however, severely limits their use: in a typical mid-tropospheric channel as much as $80\%$ of the observations are screened out simply because the scene is cloudy. 
In the context of the IR atmospheric sounding interferometer (IASI) \citep{hebert2004iasi}, \cite{Geer2019AllSkyIR} investigated the extension to all-sky assimilation of IR channels sensitive to mid- and upper-tropospheric humidity and cloud. Results showed that all-sky DA can be at least as beneficial as clear-sky DA of the same data within a high-quality operational forecasting system, confirming the value of IR sounding data even when observations are affected by cloud. 

Altogether, these results suggest that IR assimilation, and in particular its extension to all-sky conditions, represents a valuable but yet largely unused source of information for numerical weather prediction. It is worth noting that a similar path toward their successful use in DA, already occurred for all-sky microwave observations \citep{Bauer2010AllSkyMW,grenzi2026enhancing}. 

In recent years, growing interest within the scientific community turned toward the far-infrared (FIR) spectral region, roughly $100$--$667$~cm$^{-1}$. This spectral range accounts for about $50\%$ of Earth's outgoing longwave radiation, yet it remains largely unexplored, leaving a significant breach in our knowledge of the planet's radiative budget. To fill this gap, the European Space Agency selected \textit{FORUM} as its $9^{th}$ \textit{Earth Explorer} mission: a satellite dedicated to measuring FIR radiation, expected to become operational from 2028 \citep{Palchetti2020FORUM}. In preparation for this new data source, the RTM $\sigma$-IASI \citep{Amato2002SigmaIASI} has recently been extended to simulate radiances in the FIR range, resulting in the RTM $\sigma$-FORUM \citep{Masiello2024SigmaIASI}.

This work develops and presents \namemodel, a neural network capable of emulating $\sigma$-FORUM over the full FORUM spectral range, $100$--$1\,600$~cm$^{-1}$ (4\,167 channels). To the best of our knowledge, this is the first application of deep learning to the reconstruction of an interferometer's entire spectral range. A number of novel solutions have been introduced to accomplish the task. The architecture relies on a dual encoding of the inputs: surface variables are processed by a multilayer perceptron (MLP), whereas atmospheric profiles are encoded by a bidirectional long short-term memory (BiLSTM) network equipped with an attention mechanism. The latter, inspired by \cite{Li2024AllSkyMW}, was be shown to be fundamental to capture the cross-correlations between vertical layers and spectral channels in MW. To account for the spectral shape of the predicted spectra, the loss function is augmented with a term based on the Spectral Angle Mapper (SAM) \citep{kruse1993sips}, widely adopted in hyperspectral imaging \citep{li2018gdrrn,zhan2023sadgan,matin2025karma}. By penalizing the angle between predicted and target spectra, the SAM term constrains the relative distribution of intensity across channels independently of the overall magnitude, complementing the amplitude-driven MSE term. As we show in the following, the benefit of this term increases with the dimensionality of the problem, with its contribution to the overall MSE reduction growing consistently with the number of predicted spectral channels.

Since optimization problems ({\it e.g.}, DA and retrieval) often require not only the forward model but also their tangent linear (TL), we performed a quantitative analysis of the emulated Jacobian for the most relevant input variables. By leveraging the availability of the analytically computed Jacobian of $\sigma$-FORUM we could perform a direct comparison with the Jacobian of \namemodel obtained thanks its auto-differentiability's capability. This comparison is central to the present work, because automatic differentiability, and thus access to TL and adjoint models, is one of the main reasons for adopting neural network emulators in DA \citep{arcucci2026convergence,bonavita20262026}. Nevertheless the great accuracy reached by the emulator, an accurate reproduction of the radiances does not guarantee accurate reproduction of the sensitivity of the original RTM to its inputs, {\it e.g.} its Jacobian. Comparing the Jacobians of \namemodel and $\sigma$-FORUM constitutes a fully independent test of the emulator, assessing whether it has learned the physical response of the radiance to perturbations of the atmospheric state rather than a mere input--output fit. We shall see that the attention mechanism plays a key role in this regard, making the network able to adjust dynamically the weights of each atmospheric level, and thus to reconstruct the local sensitivity encoded in the Jacobians. In this sense, this work identifies in the \namemodel architecture an emergent ability to retrieve the Jacobians, i.e. a capability that was not explicitly targeted during training but arises from the structure of the network itself. 

The paper is organised as follows. Section~2 describes $\sigma$-FORUM and the dataset used for the training and validation phase of the emulator. Section~3 presents \namemodel's architecture, the loss function and the training procedure. Section~4 includes the evaluation of the accuracy of the emulated spectra, the computational performance, and the comparison between \namemodel' and  $\sigma$-FORUM' Jacobians. Conclusions and perspectives are drawn in Sect.~5.

\section{Model and Data}
\label{sec:ground_truth}

\subsection{The physics-based RTM $\sigma$-FORUM}

$\sigma$-FORUM is a pseudo-monochromatic RTM developed to simulate the Earth's emission spectrum over the range (10--2760~cm$^{-1}$).
The model exploits a set of look-up tables and parameterizations for the fast computation of the optical depths of atmospheric gasses and cloud optical properties. 
The vertical discretization is based on a grid of 60 pressure atmospheric layers spanning 1030--0.005~hPa, with an enhanced layering density in the troposphere up to about 20~km.
To speed up the calculation of multiple scattering effects, it embodies the Chou scaling approximation \citep{Chou1999,martinazzo21} and the associated Tang's adjustment scheme \citep{Tang2018}.
These approximations allows us to consider the simulated spectral radiance $R(\nu)$ at the top the atmosphere asthe sum of five physically distinct contributions:
\begin{equation}
R(\nu) = R_{s}(\nu) +R_{a}(\nu) + R_{r}(\nu) + R_{i}(\nu) + R_{Tang}(\nu),
\label{eq:total_radiance}
\end{equation}
where $R_{s}(\nu)$ is the surface term at the top of the atmosphere, $R_{a}(\nu)$ is the upwelling atmospheric emission, $R_{r}(\nu)$ is the downward infrared radiation reflected at the surface and $R_{i}$ is the solar radiation reflected at the surface. The last term, $R_{Tang}(\nu)$ is the Tang's correction term accounting for dowelling radiation backscattered by clouds and aerosols.

In this work, as we focus on the FORUM spectral range, the solar contribution $R_{i}(\nu)$ is neglected, and the network must be able to emulate the other physical processes.
The surface emission term is given by
\begin{equation}
R_{s}(\nu) = \varepsilon(\nu)\, B\!\left(\nu, T_{s}\right)\, \tau_{o}(\nu) ,
\label{eq:surface_term}
\end{equation}
where $\varepsilon(\nu)$ is the surface emissivity spectrum, $B\!\left(\nu, T_{s}\right)$ is the Planck blackbody function evaluated at the surface temperature $T_s$, and $\tau_{o}(\nu)$ is the total atmospheric transmittance along the vertical path.

The upwelling atmospheric contribution is
\begin{equation}
R_{a}(\nu) = \int_{0}^{+\infty} B\!\left(\nu, T(z)\right)\, \frac{{\rm d}\tau(\nu,z)}{\rm dz}\,{\rm dz} ,
\label{eq:atmo_term}
\end{equation}
where $B\!\left(\nu, T(z)\right)$ is the local Planck emission at the temperature $T(z)$, $z$ is the vertical coordinate, and $\tau(\nu,z)$ is the transmittance from altitude $z$ to the top of the atmosphere, whose derivative ${\rm d}\tau/{\rm dz}$ acts as a weighting function for the emission of each layer.

The reflected term $R_{r}(\nu)$ is appropriately dealt with according to the surface type. Assuming Lambertian surface:

\begin{equation}
    I_{\nu}^{r} = (1-\varepsilon(\nu))\tau_{o}(\nu) \int_{+\infty}^0 B(\nu,T(z)) \frac{d\tau(\nu,z)^{*f}}{dz}dz
    \label{ch5:third_lamb_term_sIASI_eq}
\end{equation}
where $\tau(\nu,z)^{*f}$ is the diffuse transmittance, which is defined as:

\begin{equation}
    \tau(\nu,z)^{*f} = 2\int_0^1 \tau(\nu,z)^{*} \mu d\mu
    \label{ch5:diffuse_trasmittance}
\end{equation}
Where $\tau(\nu,z)^{*}$ is the transmittance from altitude $z$ to $z=0$, and $\mu$ is the cosine of the observational zenith angle. Finally, the last term contains the Tang adjustment correction, as described by \citep{masiello25_spie}. An overview of the breadth of physical processes involved in such a wide range is provided in Tab.~\ref{tab:spectral_bands}.

\subsection{Generating the Dataset}
$\sigma-FORUM$ was used to generate the target spectra for training the network. The high-resolution radiances it produces are subsequently convolved with an Instrument Spectral Response Function (ISRF) to simulate the measured spectra. Here we assume the FORUM ISRF is assumed to be a cardinal sine function with a spectral resolution of $0.36~\mathrm{cm}^{-1}$, defined as
\begin{equation}
\mathrm{ISRF}(\tilde{\nu}) =
\operatorname{sinc}\left(
\frac{\tilde{\nu}}{\Delta\tilde{\nu}}
\right)
=
\frac{\sin\left(\tilde{\nu}/\Delta\tilde{\nu}\right)}
{\tilde{\nu}/\Delta\tilde{\nu}},
\end{equation}
where $\tilde{\nu}$ is the wavenumber and
$\Delta\tilde{\nu}=0.36~\mathrm{cm}^{-1}$ is the spectral resolution defined as $1/(2MOPD)$ where $MOPD$ is the maximum optical path difference.

\begin{figure*}
    \centering
    \begin{subfigure}{0.8\linewidth}
    \captionsetup{position=above,justification=raggedright, skip=0pt, margin=10pt, singlelinecheck=false}
        \caption{}
        \centering
        \includegraphics[width=0.9\linewidth]{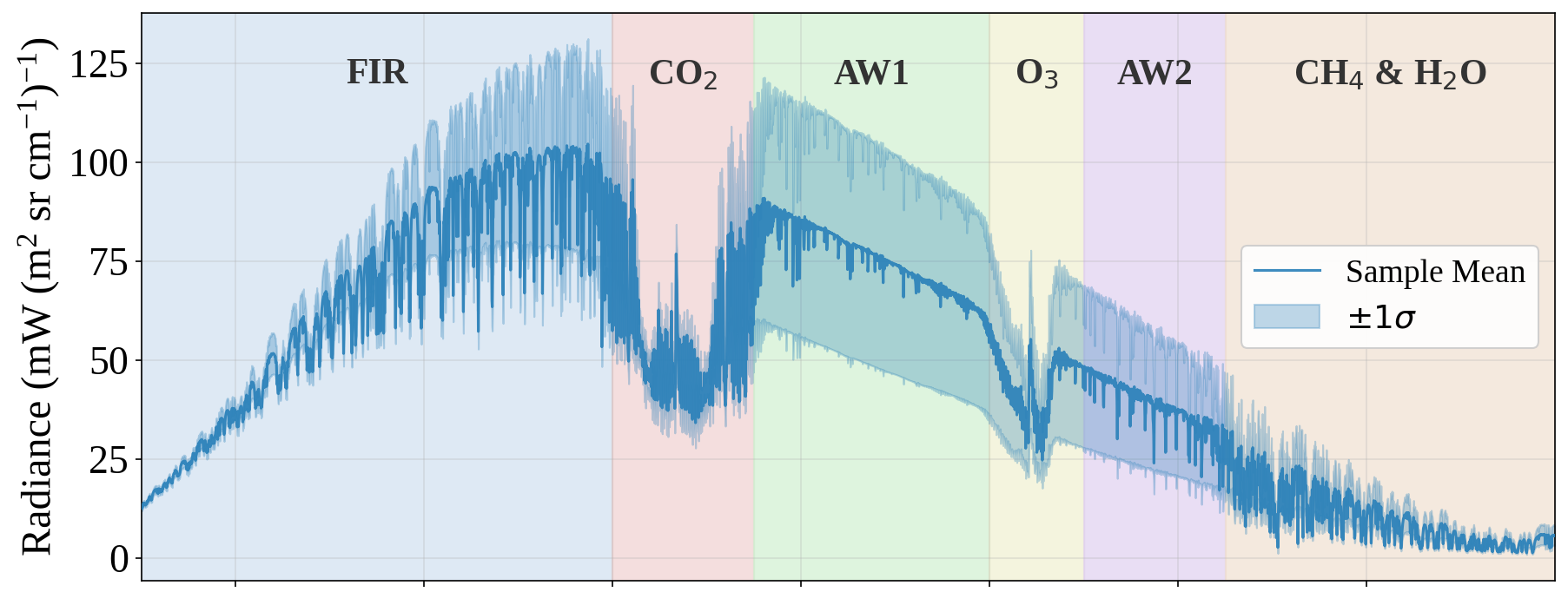}
        \label{fig:spectrum_target_rad}
    \end{subfigure}
    \hfill
    \begin{subfigure}{0.9\linewidth}
        \captionsetup{position=above,justification=raggedright, skip=0pt, margin=10pt, singlelinecheck=false}
        \caption{}
        \centering
        \includegraphics[width=0.8\linewidth]{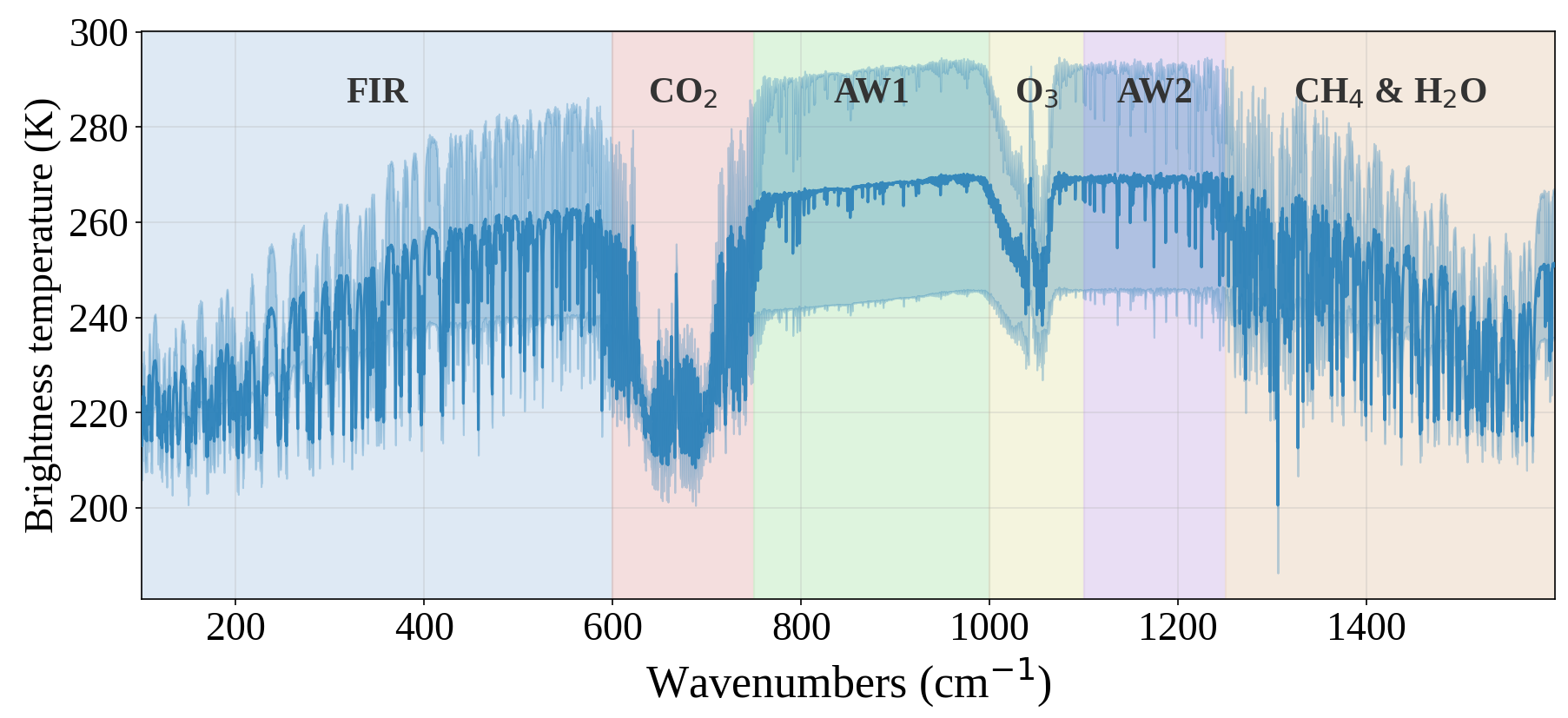}
        \label{fig:spectrum_target_bt}
    \end{subfigure}
    \caption{Radiance (a) and Brightness Temperature (b) target spectra: solid lines indicate the sample mean and the shaded areas highlight the first standard deviation. The coloured bands, described in Tab.~\ref{tab:spectral_bands}, correspond to different spectral ranges containing various physical processes.}
    \label{fig:spectrum_target}
\end{figure*}

The radiances are then converted into brightness temperatures (BT), a choice motivated by the numerical stability of the emulator training, as clarified below. As shown in Fig.~\ref{fig:spectrum_target_rad}, simulated radiances across the FORUM spectral range span approximately an order of magnitude ($\sim$0.1--175~mW\,m$^{-2}$\,sr$^{-1}$\,cm, from the far-infrared to the window region), with a strongly heterogeneous channel-wise variance. This represents a substantial challenge for the training procedure: channels with very low radiance values, such as the last band in Tab.~\ref{tab:spectral_bands} and within the strongly absorbing bands, approach zero, so that small absolute errors translate into large relative deviations. In this regime, the computation of the gradients during back-propagation can become numerically unstable, with near-zero targets amplifying or suppressing the gradient contributions in an erratic way, ultimately compromising the stability and convergence of the training. The inverse Planck transformation to BT mitigates this imbalance by a natural compression of the spectrum into a narrow, spectrally homogeneous interval ($\sim$200--300~K, see Fig.~\ref{fig:spectrum_target_bt}). In this way, all target values are reported on a comparable scale and the gradient magnitudes remain well balanced across the spectrum and the optimization proceeds in a numerically stable and better-conditioned regime. Model performance is nevertheless reported in radiance units, the space in which the FORUM Noise Equivalent Spectral Radiance (NESR) is specified; the nonlinear mapping between the two error spaces is discussed in Sect.~\ref{sec:metrics}.
%
%

\begin{table*}
\caption{Spectral bands considered in the analysis, their wavenumber ranges, and the main absorption/emission processes taking place. Except for the FIR and CO$_2$ bands, the ranges follow the IASI spectral region definitions \protect\citep{clerbaux2009monitoring}.}
\centering
\begin{tabular}{l c c p{6.5cm}}
    \hline
    {\bf Band} & {\bf Symbol} & {\bf Range} [cm$^{-1}$] & {\bf Main absorption/emission processes} \\
    \hline
    Far infrared           & FIR             & 100--600   & H$_2$O pure rotational band; dominant contribution to outgoing longwave radiation, highly sensitive to upper-tropospheric humidity and cirrus clouds \\
    Carbon dioxide         & CO$_2$          & 600--790   & CO$_2$ $\nu_2$ bending band at 667~cm$^{-1}$; strong absorption/emission used for temperature profile sounding \\
    Atmospheric window 1   & AW1             & 790--980   & Weak gaseous absorption (H$_2$O continuum); radiation mostly from the surface and top of the clouds, sensitive to $T_s$ and hydrometeors \\
    Ozone                  & O$_3$           & 1000--1070 & O$_3$ $\nu_3$ band; stratospheric ozone absorption/emission \\
    Atmospheric window 2   & AW2             & 1080--1150 & Second atmospheric window; weak H$_2$O continuum absorption, sensitive to surface and cloud emission \\
    Methane + water vapor  & CH$_4$+H$_2$O   & 1210--1600 & CH$_4$ $\nu_4$ band at 1306~cm$^{-1}$ overlapping with the H$_2$O $\nu_2$ absorption band \\
    \hline
\end{tabular}
\label{tab:spectral_bands}
\end{table*}
The physical model produced the radiances starting from the atmospheric profiles of the Numerical Weather Prediction Satellite Application Facilities (NWP-SAF) database \citep{Turner2025CAMSL137}, a collection of atmospheric reanalysis profiles carefully selected to represent the whole atmospheric variability with a limited number of samples. The dataset was originally designed to characterize cloudy-sky conditions: $82.5\%$ of the profiles are classified as ``cloudy-sky'', with medium-to-high integrated columnar values of liquid water content (LWC) and ice water content (IWC). In addition to vertical atmospheric profiles, the SAF dataset also provides surface temperatures, whereas surface emissivity spectra are extracted from a global dataset primarily anchored on observations from MODIS (Moderate Resolution Imagin Spectroradiometer) aboard NASA's Terra and Aqua satellites, combined with first-principles physical modeling and validate against IASI (Infrared Atmospheric Sounding Interferometer) \citep{Huang2016EmissivityDataset}. Regarding the emissivity, we adopted a spectral sampling strategy that depends on the spectral region: since emissivity spectra are predominantly smooth, particularly in strongly absorbing bands, subsampling these bands does not entail a significant loss of information, and retaining the full spectrum would unnecessarily increase the computational cost. We therefore retained all channels (maximum spectral resolution) within the atmospheric windows (AW1 and AW2), where surface properties play a critical role, and selected one channel out of every six elsewhere. 

Finally note that, two of the atmospheric variables accepted by the physical model are not provided to the emulator: the Hydrogen Deuterium Oxide (HDO) and carbonyl sulfide (OCS). Since the HDO abundance depends on that of water vapour, the two variables are not independent, and the network would be unable to separate their contributions to the spectrum, effectively treating HDO and H$_2$O as a single variable; including HDO would thus add redundant input dimensions without independent information. The same argument applies to OCS, whose abundance is tied to that of sulphur dioxide (SO$_2$). The training and validation sets contain 64\,000 and 16\,000 samples, respectively. The test set counts 10\,000 samples. Table~\ref{tab:input_variables} lists all the input variables provided to the emulator.

\begin{table*}
    \caption{Input atmospheric variables of the state vector ingested by the model.}
    \centering
    \begin{tabular}{l c c c | l c c c}
        \hline
        {\bf Variable} & {\bf Symbol} & {\bf Unit} & {\bf Type} & {\bf Variable} & {\bf Symbol} & {\bf Unit} & {\bf Type} \\
        \hline
        Pressure              & $P$       & mbar           & Profile & Nitric acid             & $HNO_3$      & ppv          & Profile \\
        Temperature            & $T$       & K             & Profile & Ammonia                 & $NH_3$       & ppv          & Profile \\
        Water vapor            & $H_2O$    & g\,kg$^{-1}$ & Profile & Tetrafluoromethane      & $CF_4$       & ppv          & Profile \\
        Carbon dioxide         & $CO_2$    & ppv          & Profile & Liquid water content    & $LWC$        & kg\,kg$^{-1}$ & Profile \\
        Ozone                  & $O_3$     & ppv          & Profile & Liquid effective radius & $r_l$        & $\mu$m        & Profile \\
        Nitrous oxide          & $N_2O$    & ppv          & Profile & Ice water content       & $IWC$        & kg\,kg$^{-1}$ & Profile \\
        Carbon monoxide        & $CO$      & ppv          & Profile & Ice effective radius    & $r_i$        & $\mu$m        & Profile \\
        Methane                & $CH_4$    & ppv          & Profile & Surface temperature     & $T_s$        & K             & Scalar \\
        Sulphur dioxide        & $SO_2$    & ppv          & Profile & Surface emissivity      & $\epsilon_s$ & --            & Spectrum \\
        \hline
    \end{tabular}
    \label{tab:input_variables}
\end{table*}
\section{Methodology}
\label{sec:methods}
\subsection{Architecture}
Previous studies have shown that the forward radiative transfer problem can be effectively approximated with good accuracy by Bidirectional Recurrent Neural Networks (BRNNs) \citep{Ukkonen2022MLRadiativeTransfer, Li2024AllSkyMW}. These previous studies focused primarily on the short wave (SW) and MW radiation computation, where the cloudy atmosphere is quasi transparent to radiation and surface contributions, therefore, play a more prominent role. On the contrary, in the infrared domain considered here, radiative transfer is strongly governed by atmospheric emission and absorption along the profiles, making the explicit representation of vertical dependencies particularly important. This characteristic makes bidirectional architectures especially suitable for the infrared problem as they can account for information propagating along the vertical atmospheric column in both directions. This is consistent with the results of \citep{Hafner2025}, who employed bidirectional recurrent architectures to estimate atmospheric heating rates and whose interpretability analysis showed promise for understanding the physical information captured by the network across the vertical layers. 

Building on this evidence, we propose here a bidirectional Long Short-Term Memory (BiLSTM)
network (with 3 layer stacked) that sequentially processes the vertical profiles of the atmospheric variables. The network comprises 16 features at each of the 60 height levels, with the two recurrence directions mirroring the upward- and downward-propagating streams of the two-stream approximation of radiative transfer. A schematic of the network functioning is given in Fig.~\ref{fig:architecture}. The dimension of the hidden space was set to 128, a choice guided by the outcome of the hyperparameter tuning phase, which considered the set [32, 64, 128, 256]. A key architectural difference with respect to \citep{Li2024AllSkyMW} lies in the treatment of surface information. Whereas in \citep{Li2024AllSkyMW} the surface descriptors are supplied to the recurrent encoder together with the atmospheric profiles, here the two groups of variables were processed in different ways. Surface temperature and emissivity are encoded by a dedicated Multi-Layer Perceptron (MLP, {\it cf} Fig.~\ref{fig:architecture}) with one layer and a Tanh as activation function (to be consistent with the activation functions already present in the LSTM), whose latent representation is used to initialize the hidden and cell states of the BiLSTM. In this way, the network is explicitly encouraged to start from an encoded surface-emitted radiance and to progressively update it with the contribution of each atmospheric layer, in analogy with the integration of Schwarzschild's equation where surface emission acts as the boundary condition of the radiative transfer along the
vertical path. 

Finally, inspired by \cite{Li2024AllSkyMW}, a cross-attention mechanism
\citep{Vaswani2017Attention} is applied in the latent space of the network: a learnable query vector is associated with each of the 4167 output channels, while keys and values are obtained as linear projections of the BiLSTM hidden states, and the attention logits are scaled by a learnable temperature $\tau$. This technique aims to capture the cross-correlation between the single vertical layer and the spectral channel, so as to identify and quantify the contribution to the final radiance. The attention output, which weights each vertical layer according to its relevance for a given channel, is then mapped to the predicted radiances in the final part of the pipeline ({\it cf} Fig.~\ref{fig:architecture}).

\begin{figure*}[h]
    \centering
    \includegraphics[width=1\linewidth]{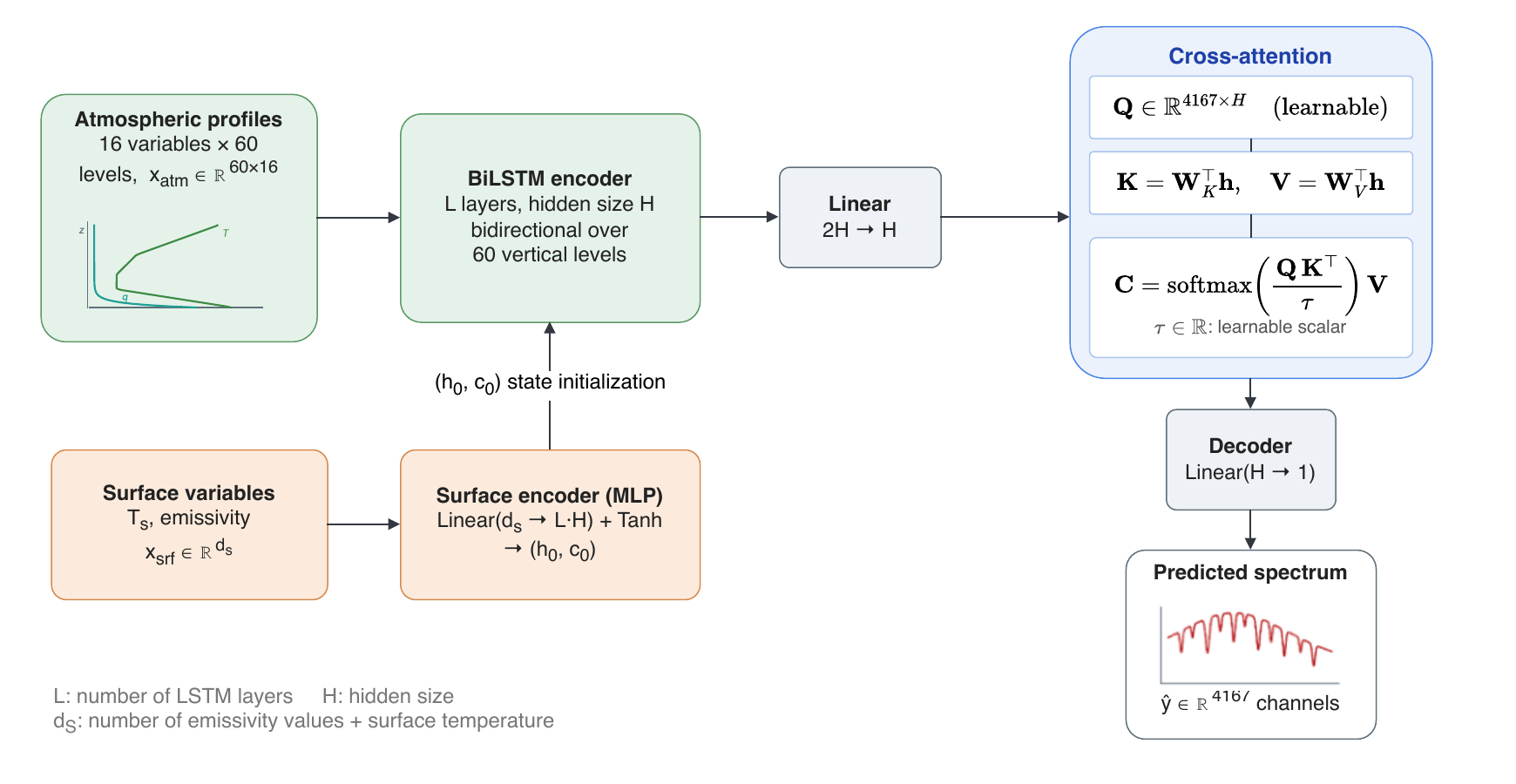}
    \caption{Architecture of the proposed emulator. The atmospheric profiles (light green) feed into a BiLSTM encoder (light green), while the surface variables (tan) pass through an MLP encoder (tan). These are linearized (white) and combined via a cross-attention module (light blue), which then feeds into a decoder (grey) to generate the predicted spectrum (red). $L$, $H$, and $d_s$ represent 3, 128, and 600 key dimensions, respectively.}
\label{fig:architecture}
    \label{fig:architecture}
\end{figure*}
 
\subsection{Loss Function}
\label{sec:loss_function}
Due to the different physical processes involved in the ample spectral range
considered here, the spectral shapes differ significantly among
atmospheric configurations, making the accurate reconstruction of the spectrum's shape as important as the reconstruction of its
overall intensity. A common L$_2$-type mean squared error (MSE) loss, however, would penalize channel-wise deviations independently: it therefore does not distinguish between errors in the overall intensity and distortions of the spectral shape, and it is dominated by the channels with the largest absolute deviations. We address this limitation by introducing
the Spectral Angle Mapper (SAM) \citep{kruse1993sips} as an
additional term in the loss function.
The SAM quantifies the similarity between the predicted and reference spectra by computing the angle between the corresponding vectors in spectral space: it is insensitive to the overall scale of the spectra and penalizes only
mismatches in the spectral \emph{shape}. Since the angular part is already included in the MSE term, the actual impact of the SAM is not trivial. An heuristic mathematical interpretation of the complementarity between the two MSE and SAM, based on their gradients, is provided in appendix \ref{sec:appendix_a}, while sensitivity experiments on the number of predicted channels are presented in Sect.~\ref{sec:shape}, where it is discussed that the beneficials of SAM increase with the number of channels involved. The target loss function adopted in this work is given in Eq.~\eqref{eq:loss}, 
\begin{equation}
    \mathcal{L}
    = \frac{1}{N}\sum_{i=1}^{N} \big\lVert \mathbf{p}_i - \mathbf{t}_i \big\rVert_2^2
    + \frac{\lambda}{N}\sum_{i=1}^{N}
    \arccos\!\left( \frac{\mathbf{p_i} \cdot \mathbf{t_i}}
    {\|\mathbf{p_i}\|\,\|\mathbf{t_i}\|} \right),
    \label{eq:loss}
\end{equation}
with $\textbf{p}_i\in\mathcal{R}^{\rm N_{ch}}$ and $\textbf{t}_i\in\mathcal{R}^{\rm N_{ch}}$ referring to the predicted and target vector for the i-th scenario respectively; ${\rm N_{ch}}$ is the number of channels. The hyperparameter $\lambda\in\mathcal{R}$, weighting the
relative contribution of the SAM term over the MSE, was set to $\lambda=0.5$ following an optimization procedure over the candidate values ${0.3,0.5,0.7,1}$.

\subsection{Training Strategy}

As usual in deep learning, for training stabilization purposes, both input and output data are standardized using a z-score procedure, with statistics computed on the training set only, in order to prevent any information leakage from the validation and test sets. The two ends of the network are however treated differently: each input variable is rescaled to zero mean and unit variance using its own per-feature statistics, so that quantities with heterogeneous physical units and
dynamic ranges contribute comparably to the input representation, whereas the output
brightness temperatures are standardized with a single global mean and
variance computed over all channels and training scenarios. 

This ``global'' choice for the outputs preserves the relative amplitude of the spectral
channels, {\it i.e.}\ the shape of the spectrum, which a per-channel rescaling
would otherwise flatten.
A \emph{reduce-on-plateau} scheduling policy is adopted: the initial
learning rate of $10^{-3}$ was reduced by a factor of $0.3$ whenever the validation loss did not improve for 20 consecutive epochs, allowing the optimizer to take
progressively finer steps as it approaches a minimum. In addition, an early
stopping criterion with a patience of 20 epochs is employed, terminating the
training when no further improvement of the validation loss is observed and
thus preventing overfitting, with the model weights restored to those of the
best-performing epoch. Regularization is further enforced through an adaptive weight decay scheme.
The decay coefficient is initialized to the almost negligible value of $10^{-10}$ to avoid constraining the model in the early stages of training, and is then increased by a factor of $100$ whenever the validation loss exceeded the training loss for more than 5 consecutive epochs. This is motivated by the presence of SAM, that acts as regularization term. The mechanism activates a stronger $L_2$ penalty only when a systematic generalization gap emerges, dynamically balancing model capacity and generalization without requiring a manual tuning of the regularization strength. During the training, however, no gap was observed and so there was not need to apply the $L_2$ regularization.

\begin{table}[htbp]
\caption{Hyperparameters and training procedures.}
\centering
\begin{tabular}{l c}
    \hline
     Procedure/Hyperparameter & Setting \\
    \hline
    Optimizer                     & Adam \citep{kingma2014adam}\\
    Initial learning rate         & $10^{-3}$ \\
    LR reduction factor           & $\times0.3$ \\
    LR patience                   & 20 epochs \\
    Final learning rate                   & $2\times10^{-6}$ \\
    Early stopping patience       & 30 epochs \\
    Training Epochs & 810 \\    
    Initial weight decay          & $10^{-10}$ \\
    Weight decay increase factor  & $\times100$ \\ 
    Weight decay patience  & 5 \\ 
    Final weight decay & $10^{-10}$ \\
    \hline
\end{tabular}
\label{tab:hyperparams}
\end{table}

\subsection{Evaluation Metrics}
\label{sec:metrics}
The results presented in the following section are analyzed using a set of
complementary metrics, all defined in terms of the prediction error
\begin{equation}
    \centering
    \epsilon_{i,\nu} = p_{i,\nu} - t_{i,\nu},
    \label{eq:error}
\end{equation}
{\it i.e.}\ the signed difference between the predicted and the reference radiance
for the $i$-th test scenario at spectral channel $\nu$. Unless otherwise
stated, all metrics are computed channel-wise by aggregating the error
over the $N$ test scenarios independently for each spectral channel. This makes possible to examining their spectral behaviour across the full range of wavenumbers. The Root Mean Square Error at channel $\nu$ (RMSE$_\nu$) then reads:
\begin{equation}
    \mathrm{RMSE}_\nu =
    \sqrt{\frac{1}{N} \sum_{i=1}^{N} \epsilon_{i,\nu}^{2}}.
    \label{eq:rmse}
\end{equation}
Although the emulator is trained in the BT space
(Sect.~\ref{sec:ground_truth}), all metrics are evaluated on radiances, since
the NESR requirements of FORUM are given in radiance space. The two error
spaces are not related by a simple rescaling: because the Planck function is
nonlinear, a BT error $\epsilon_{BT}$ maps into a radiance error

\begin{equation}
    \epsilon_{rad} \approx (\frac{{\rm d}R}{{\rm dBT}})\,\epsilon_{BT},
\end{equation} 

with a local sensitivity ${\rm d}R/{\rm dBT}$ that
depends both on the wavenumber and on the temperature of the scene.
\section{Results}
\subsection{Emulator's Accuracy Assessment}
\begin{figure*}
    \centering
    \includegraphics[width=1\linewidth]{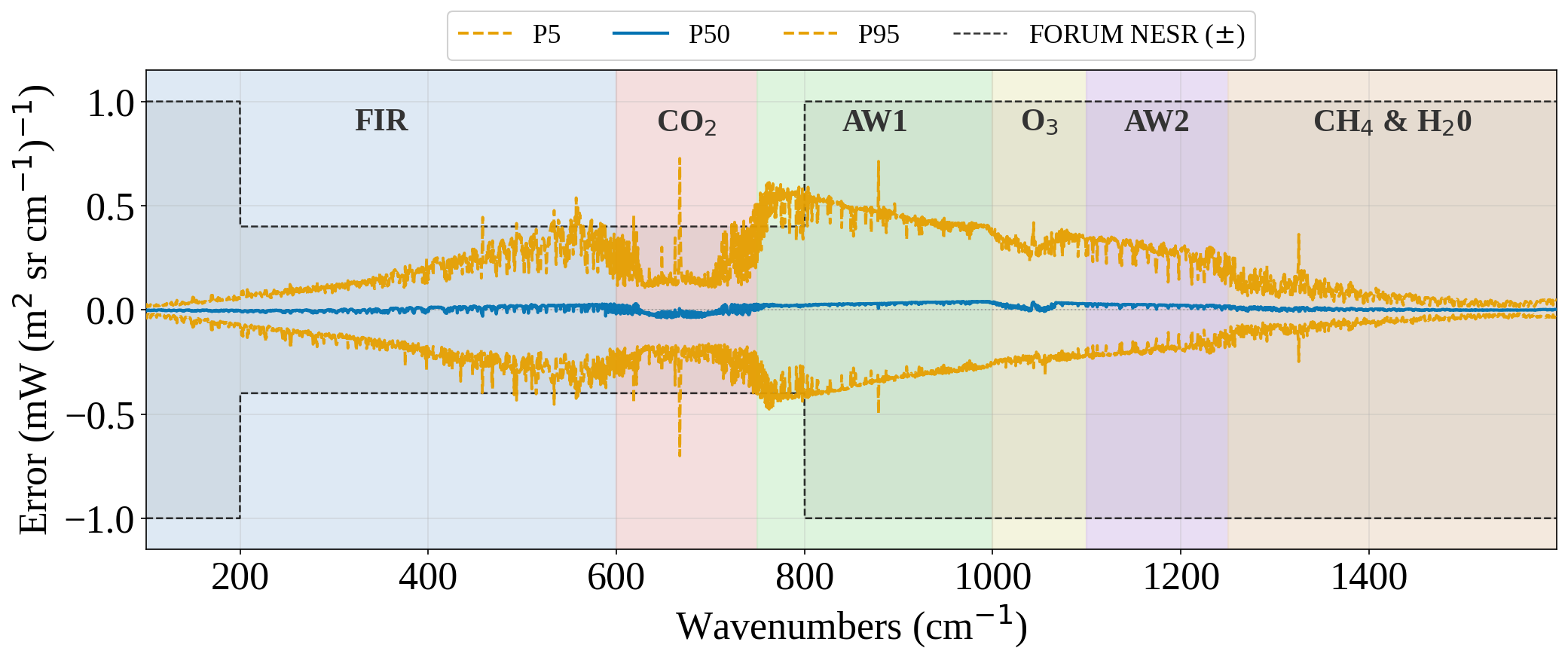}
        \caption{$5^{th}$ (lower yellow), $50^{th}$ (blue) and $95^{th}$ (upper yellow) percentiles of the error of the emulator over the whole spectrum. The $5^{th}$ and $95^{th}$ percentiles delimit the band containing the central 90\% of the errors. Coloured bands mark the FIR, CO$_2$, AW1, O$_3$, AW2 and CH$_4$ spectral regions (see Tab.~\ref{tab:spectral_bands}); the dashed lines show the symmetric $\pm$NESR threshold of the FORUM instrument.}
    \label{fig:error_all}
\end{figure*}

In this section we present the results obtained with the emulator. In order to assess the generalization capability of the model, its performance is evaluated on the test set covering the full range of atmospheric configurations and surface types together. Figure~\ref{fig:error_all} displays the $5^{th}$, $50^{th}$ and $95^{th}$ percentiles of the error as a function of wavenumber, so that the range delimited by the $5^{th}$ and $95^{th}$ percentiles encloses the central 90\% of the error distribution. The $50^{th}$ percentile ({\it i.e.} the median) lies essentially on zero across the whole spectral range, indicating the absence of any appreciable systematic bias. Moreover, the central 90\% of the errors is well within the NESR of the FORUM satellite, meaning that the error remains below the instrument noise level. The near-zero behaviour of the median indicates that the emulator is practically unbiased, with no systematic over- or under-estimation of the radiance in any spectral region. Looking at the individual spectral intervals, the error spread is largest in the CO$_2$ absorption band around 667~cm$^{-1}$, and at the transition between the FIR and the first atmospheric window (AW1). Nevertheless, even in these regions the $5^{th}$--$95^{th}$ percentile band remains within the $\pm$NESR threshold (dashed lines). In the FIR region below $\sim$600~cm$^{-1}$ and in the atmospheric window regions (AW1 and AW2), the error envelope is instead well below the instrumental noise, indicating that the uncertainty associated with the emulator predictions is negligible compared with the observational error. A similar behaviour is found in the O$_3$ band and in the CH$_4$ and H$_2$O region at the high-wavenumber end of the spectrum, where the residual spikes correspond to isolated sharp absorption lines.

\begin{figure*}
    \centering
    \begin{subfigure}{0.9\linewidth}
        \captionsetup{position=above,justification=raggedright, skip=0pt, margin=10pt, singlelinecheck=false}
        \caption{}
        \centering
        \includegraphics[width=\linewidth]{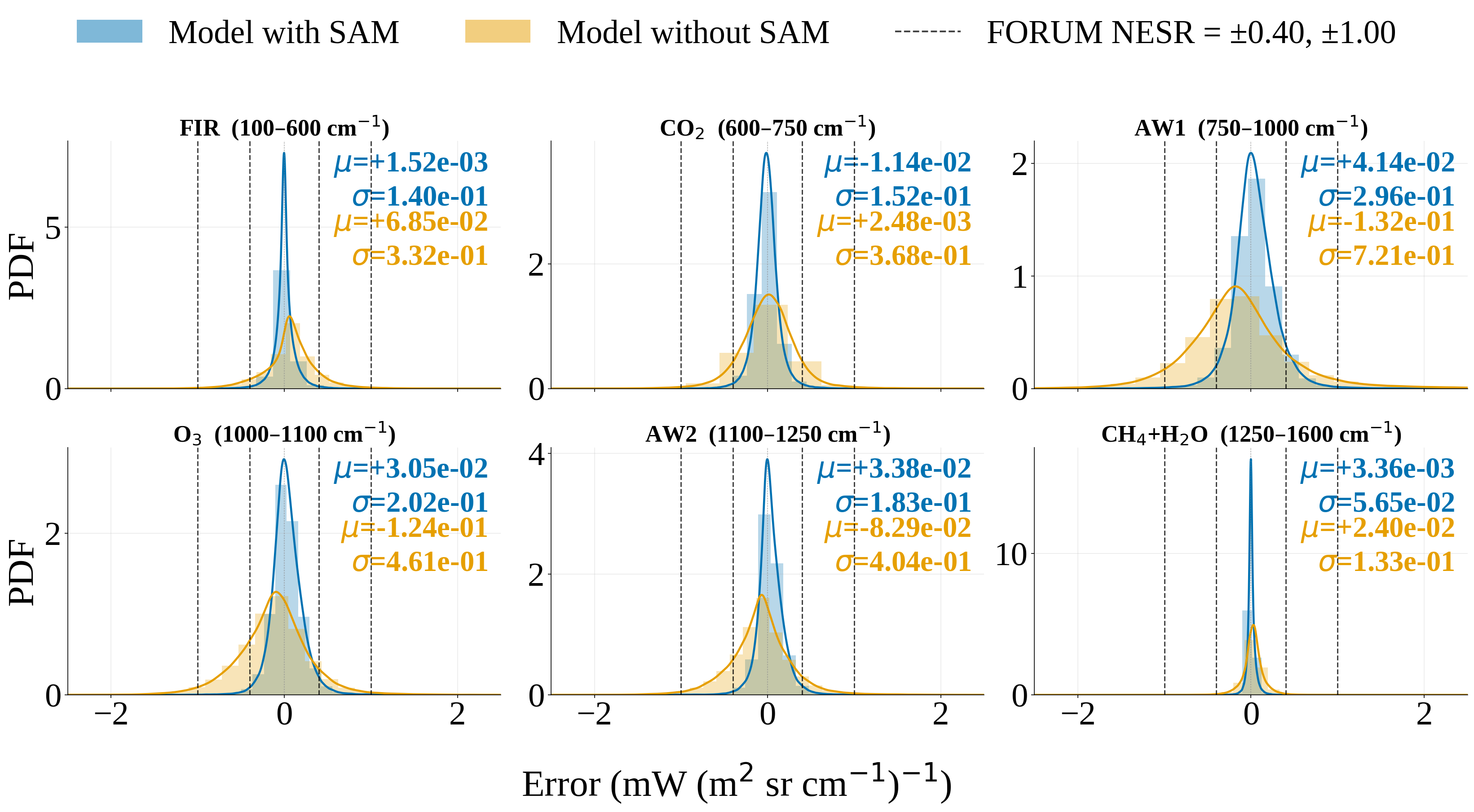}
        \label{fig:boxplot_rmse_per_band}
    \end{subfigure}
    \hfill
    \begin{subfigure}{0.9\linewidth}
        \captionsetup{position=above,justification=raggedright, skip=0pt, margin=10pt, singlelinecheck=false}
        \caption{}
        \centering
        \includegraphics[width=\linewidth]{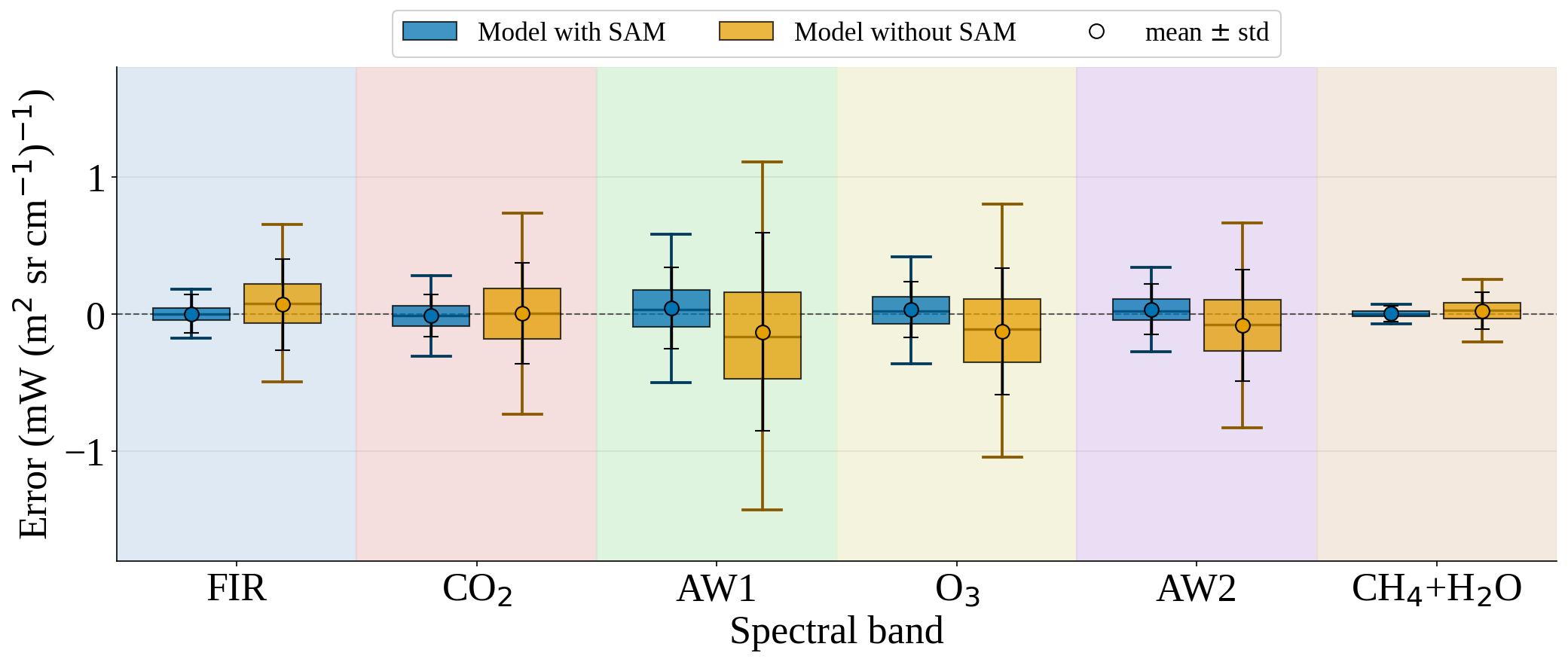}
        \label{fig:boxplot_mbe_per_band}
    \end{subfigure}
    \caption{Distribution of the per-channel spectral error, grouped by spectral band, for the full-spectrum emulator trained with the SAM-based loss (blue) and without it (orange): (a) PDFs of errors for each spectral ranges compared with the NESR of the instrument, (b) Boxplots of error distributions.  span the interquartile range within each band equipped with colored whiskers, with the median marked by the horizontal line; the overlaid black markers indicate the mean $\pm$ one standard deviation.}
    \label{fig:boxplot_per_spectrum}
\end{figure*}
To isolate the contribution of the SAM penalty term in Eq.~\ref{eq:loss}, two identical emulators were trained, with and without the SAM in the loss. The comparison in Fig.~\ref{fig:boxplot_per_spectrum} shows that the SAM term systematically narrows the error distributions in each of the six spectral bands without introducing any appreciable bias (the mean error remains centred around zero). In particular, the Probability Density Functions (PDFs) of the per-band errors (Fig.~\ref{fig:boxplot_rmse_per_band}) show that in every band the SAM-based distribution (blue) is both narrower and more sharply peaked around zero than its counterpart trained without the SAM term (orange).
The effect is evident in the AW1 and CH$_4$+H$_2$O regions, where the SAM error distributions are markedly more peaked around zero than
their no-SAM counterparts: in AW1 the standard deviation drops from $\sigma \approx 0.72$ to $0.29$~\radunit and the mean
bias from $\mu \approx -0.13$ to $+0.042$~\radunit,
while in the CH$_4$+H$_2$O band $\sigma$ is halved (from $\approx 0.13$ to
$0.056$~\radunit) with a negligible bias in both configurations. A similar
behaviour is found in the O$_3$ band, where the no-SAM distribution is visibly
shifted towards negative errors ($\mu \approx -0.12$~\radunit), whereas the SAM
configuration remains essentially unbiased ($\mu \approx +0.03$~\radunit), with
$\sigma$ reduced from $\approx 0.46$ to $0.20$~\radunit.Overall, the
SAM term reduces the standard deviation by roughly a factor of two in all of the
six bands, with the largest absolute reductions in the AW1 and O$_3$
regions, followed by the AW2 window; a smaller but equally consistent
narrowing is observed in the FIR and CO$_2$ bands. The boxplots (Fig.~\ref{fig:boxplot_mbe_per_band}) confirms the same behaviour: without the SAM term the emulator develops band-dependent systematic errors, underestimating the radiance in the AW1, O$_3$, and AW2 regions and slightly overestimating it in the FIR
and CH$_4$+H$_2$O bands. Such a structure, with biases of opposite sign
in adjacent bands, is particularly problematic because it distorts the
shape of the spectrum even when the spectrally integrated error is
small. The SAM-based model, in contrast, not only remains essentially
unbiased in all six bands (making it more suitable for DA purposes; \citet{Carrassi2018DAoverview}), but it also exhibits markedly narrower
interquartile ranges and whiskers. Since the SAM term constrains the angular consistency ({\it i.e.}, the shape) of the predicted spectrum, it effectively prevents the model from trading accuracy in
one spectral region for another, yielding an error that is both smaller and more uniformly distributed across the whole spectrum. 

\begin{figure}
    \centering
    \includegraphics[width=0.8\linewidth]{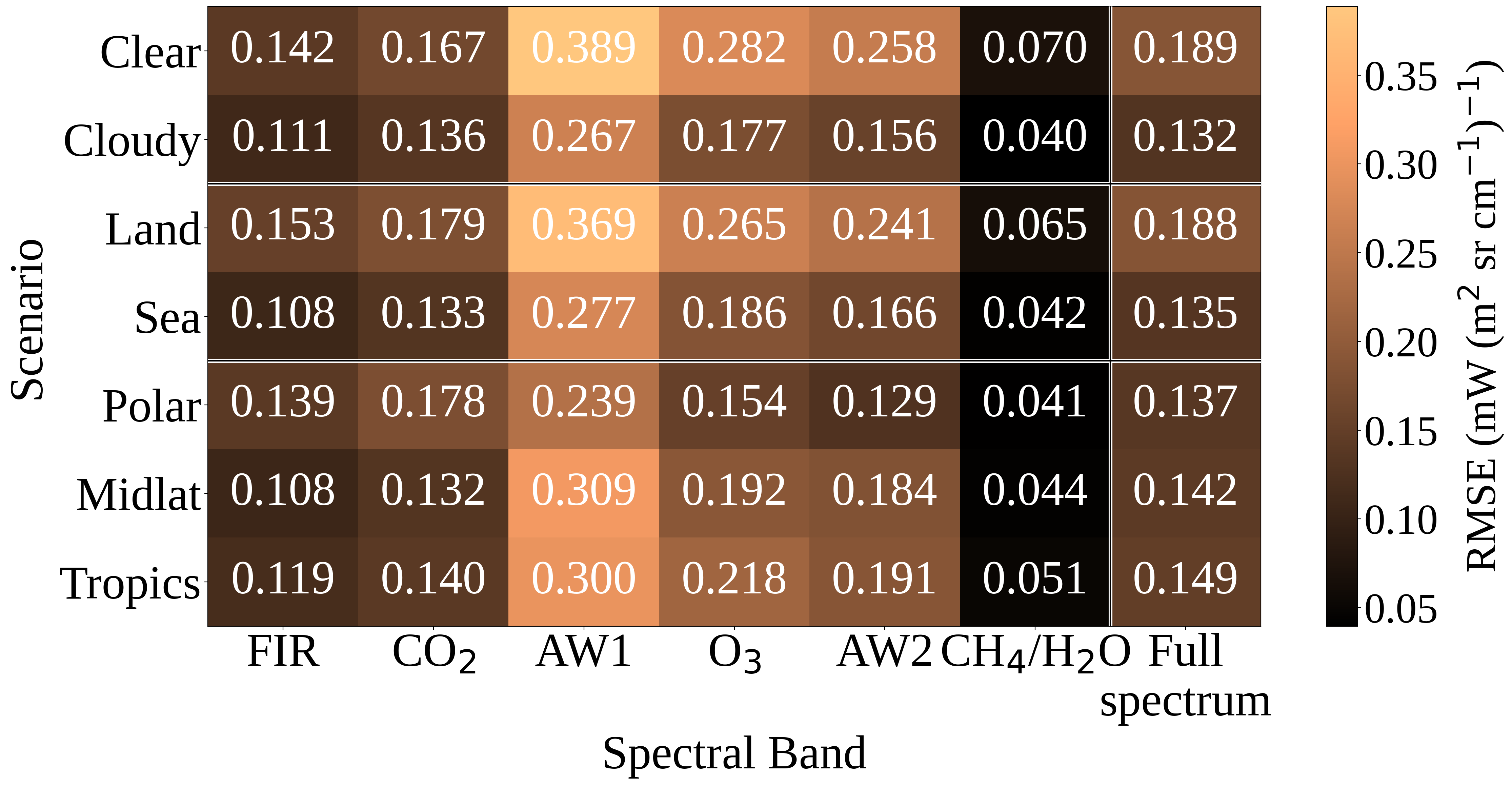}
    \caption{Heatmap of the RMSE, in radiance units \radunit,
    for different scenario (rows) and spectral range (columns). The RMSE
    is first computed channel by channel over all the samples of that subset, and then averaged over the channels falling within each spectral range (see Tab.~\ref{tab:spectral_bands}).}
    \label{fig:heatmap_rmse}
\end{figure}

Now, the analysis is then refined by testing the emulator on several subsets of the test data, grouped according to specific atmospheric configurations and surface types, in order to assess how its accuracy varies across different conditions. Figure~\ref{fig:heatmap_rmse} reports the mean spectral RMSE for each spectral band and different portion of the globe and/or surface characteristics. Although the clear-sky configuration is a comparatively easy problem to solve from a radiative-transfer standpoint, in our dataset this configuration accounts for only 16\,932 scenarios, substantially fewer than the cloudy ones (63\,068). Similarly, land surface scenarios are also under-represented in our dataset, comprising only 13\,869 scenarios out of 80\,000; the remaining 66\,131 are over oceans. This sample-size imbalance restricts the amount of training data available to the emulator for surface-dominated radiative regimes, resulting in larger RMSEs across all bands. Finally, it should be noted that land surfaces exhibit a very large variability in their radiative properties, which could further affects the quality of the reconstruction.

Besides the characteristics of the scenario, the RMSE appears largely driven by the spectral range. As it could be anticipated by looking at Fig.~4, Fig.~6 further reveals that the RMSE varies by up to a factor of five across bands within the same scenario, peaking in the AW1 window and reaching its minimum in the CH$_4$+H$_2$O region, while the spread across scenarios within a given band is comparatively modest. This band dependence largely reflects the natural variability of the radiance field depicted in Fig.~\ref{fig:spectrum_target_rad}.

\subsection{Inter-channel correlation and the role of SAM}
\label{sec:shape}
A distinctive feature of \namemodel is its hyperspectral nature: the emulator predicts the whole set of channels jointly, as a single spectral vector, rather than treating each channel independently. This architectural choice makes it possible to capture inter-channel correlations, which have been shown to have a strong impact on the quality of infrared radiance data assimilation \citep{boorman2016, coopman2020}. In this framework, the SAM penalty term in the loss function, Eq.~\ref{eq:loss}, plays a central role: by maximizing the alignment between the predicted and target spectral vectors, it helps reproduce the shape of the spectra and, with it, the way channels co-vary. It is therefore reasonable to expect that its benefit grows commensurately with the dimension of these vectors, {\it i.e.} with the number of channels.

The validity of this expectation is investigated by training two versions of \namemodel, with and without the SAM penalty, and by comparing across four configurations of increasing spectral
density, differing in the number of predicted channels $K$. The first
uses $K=2$ channels (370 and 910~cm$^{-1}$), the minimum number for which
a spectral angle of Eq.~\ref{eq:loss} can be defined; with a single channel,
output vectors are actually scalars and the notion of spectral shape degenerates.
The second uses $K=8$ channels, chosen so that every spectral band in Tab.~\ref{tab:spectral_bands} is represented, thereby covering all the physical processes considered.
The third draws $K=100$ channels at random
from the FORUM grid, providing a denser sampling, while the fourth uses
the full FORUM spectrum ($K=4\,167$ channels).

\begin{figure}
    \centering
    \includegraphics[width=0.6\linewidth]{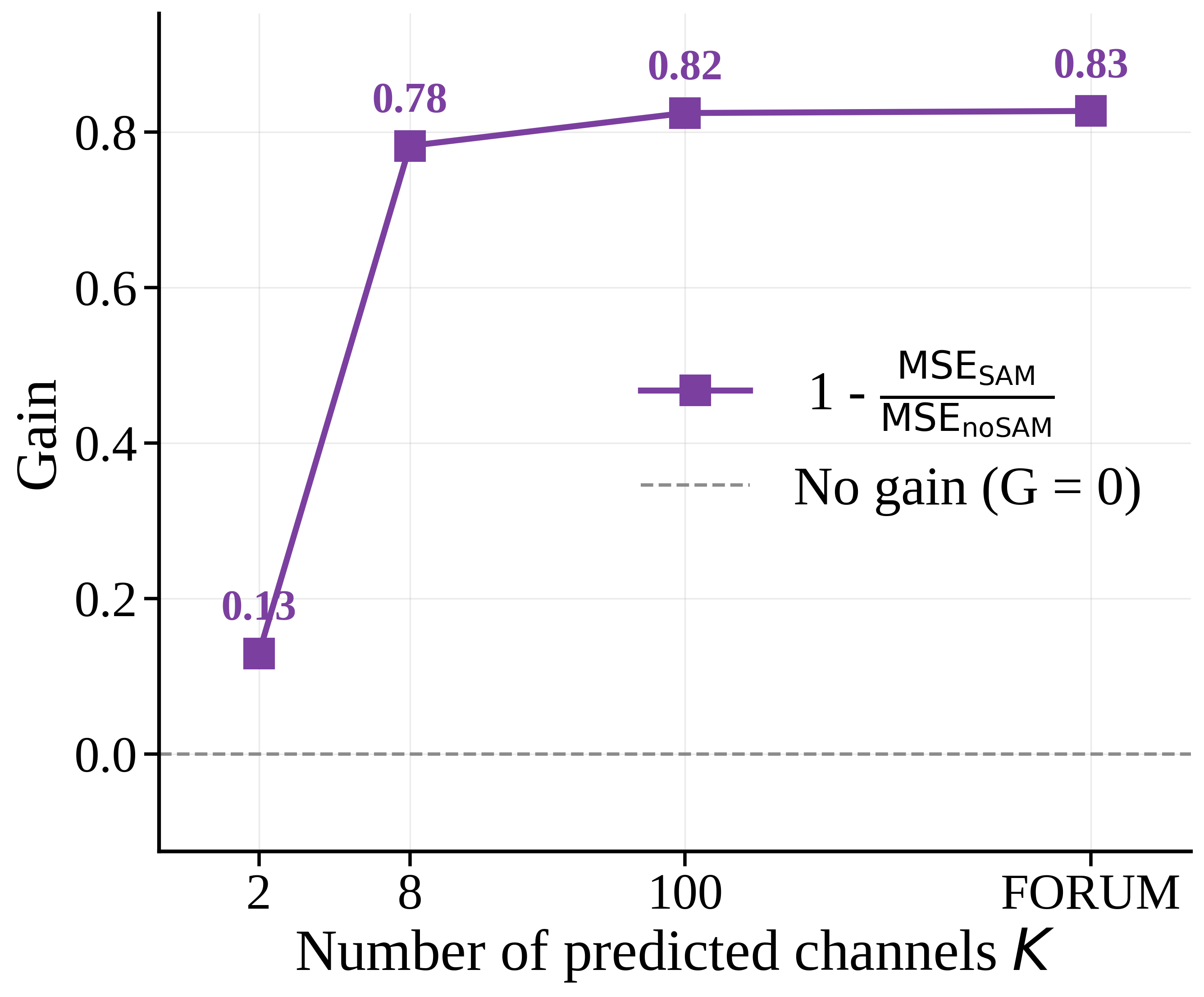}
    \caption{Gain $G_{MSE}$ as a function of the number of predicted channels $K$.}
    \label{fig:mse_gain}
\end{figure}

The possible benefit coming from SAM is computed by estimating the  gain 
\begin{equation}
    G_{{\rm MSE}} = 1- \frac{\mathrm{MSE}_{{\rm SAM}}}{\mathrm{MSE}_{{\rm noSAM}}}
\end{equation} 
which is positive whenever the emulator trained with SAM achieves a lower MSE than its counterpart trained without it.
As shown in Fig.~\ref{fig:mse_gain}, that displays $G_{{\rm MSE}}$ as a function of $K$, the gain is always positive and increases monotonically with the number of predicted channels $K$, with the largest increase between $K=2$ and $K=8$ and a tendency to plateau for larger $K$. 
This finding corroborates our hypothesis and further indicates that the improvement introduced by the SAM term is general rather than confined to specific channel pairs.

This behaviour is a direct consequence of how each loss is optimized. The MSE term is separable across channels: it is a sum of per-channel squared errors, so the gradient and the minimum reaching each channel depends only on that channel's own residual, and the  individual channel's contribution to the full loss are independent to each other. As a result, without SAM the training is not ``discouraged'' from routing the same dominant, easily learned modes of variability \citep{rahaman2019} into channels that are, in the true spectrum, almost unrelated. The SAM term, by contrast, depends on the angle between the full predicted and true spectral vectors, so the gradient for each channel is coupled to the residuals of all the others: the prediction is rewarded only when the relative shape of the spectrum, {\it i.e.} the way channels co-vary, matches the target. As more channels are added, this coupling acts on a growing number of inter-channel relationships, pushing the model to reproduce the true correlation structure across the spectrum rather than a single shared mode. This additional inter-channel constraint is what allows the emulator with SAM model to capture more complex modes of variability.

\subsection{Assessment of the Emulator Jacobian}
In this section, we compute the Jacobian of the \namemodel outputs with respect to selected input variables and compare it with its analytical counterpart from the physics-based model. We also compute the Jacobian for a network trained without the attention mechanism to investigate its impact on the predicted sensitivities. The Jacobian matrix $\mathbf{J}$ has elements 

\begin{equation}
    J_{\nu j}^{x} = \frac{\partial R_{\nu}}{\partial x_j},
\end{equation}

which express the sensitivity of the radiance  at spectral channel $\nu$ to the input variable $x_j$ at the vertical level $j$, such as the temperature or the concentration of an absorbing gas at a given level. $\mathbf{J}$ is a key ingredient of both physical retrievals and DA: it represents the linearised observation operator, while its transpose represents the corresponding adjoint. For physics-based models, deriving and maintaining the corresponding tangent linear and adjoint codes is notoriously demanding. In \namemodel, instead, $\mathbf{J}$ is obtained directly by automatic differentiation of the trained network, with no additional development effort. 

\begin{figure*}
    \centering
    \begin{subfigure}{\linewidth}
    \captionsetup{position=above,justification=raggedright, skip=0pt, margin=10pt, singlelinecheck=false}
        \centering
        
        \caption{}
        \includegraphics[width=\linewidth]{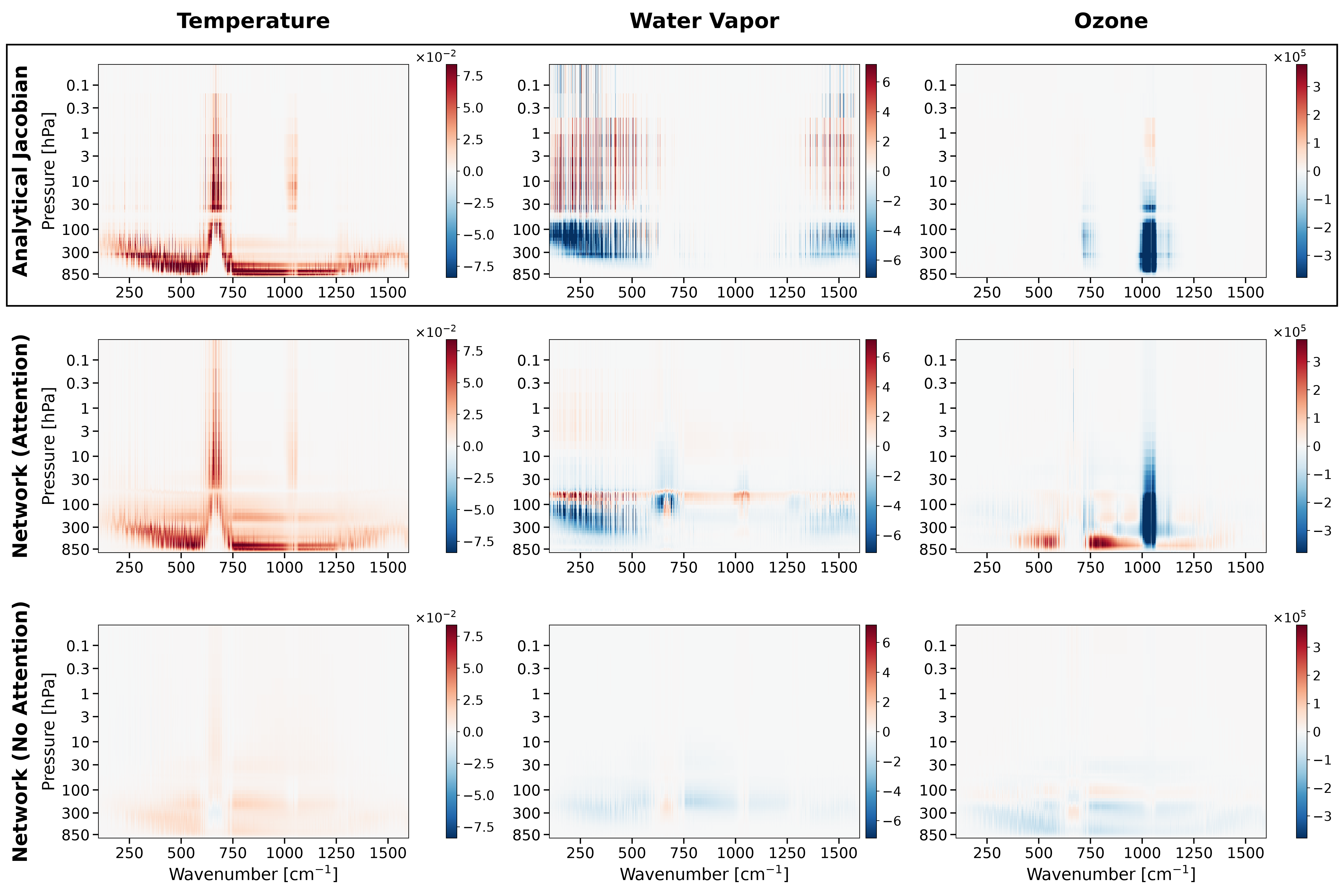}
        \label{fig:jacobian_comp}
    \end{subfigure}

    \vspace{0.5em}

    \begin{subfigure}{\linewidth}
        \captionsetup{position=above,justification=raggedright, skip=0pt, margin=10pt, singlelinecheck=false}
        \centering
        
        \caption{}
        \includegraphics[width=0.9\linewidth]{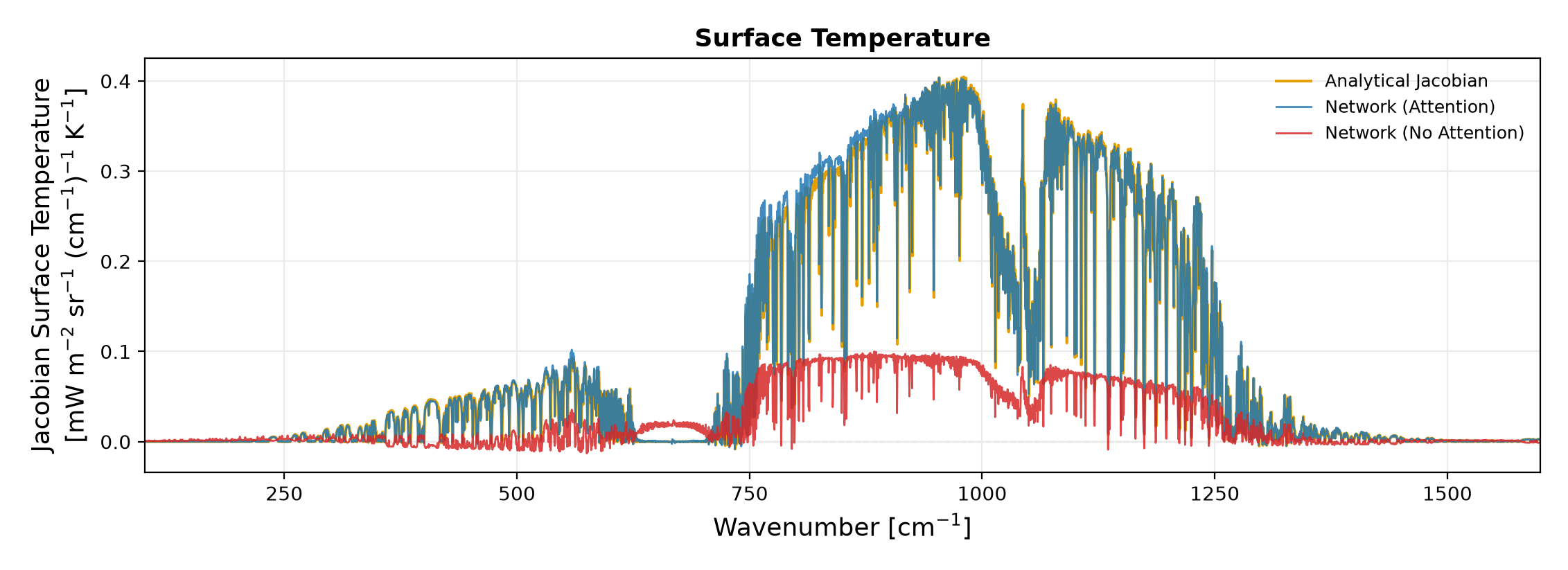}
        \label{fig:jacobian_ts}
    \end{subfigure}

    \caption{Comparison between the analytical Jacobian (top row) and those obtained from the network with (mid row) and without (bottom row) attention, averaged over 100 random samples of the test set. Panel a) displays the Jacobian's entries with respect to the vertical profiles of temperature, water vapor and ozone (left to right). Units are omitted in the panel a) for readability and are, from left to right: mW\,m$^{-2}$\,sr$^{-1}$\,(cm$^{-1}$)$^{-1}$\,K$^{-1}$ for temperature, mW\,m$^{-2}$\,sr$^{-1}$\,(cm$^{-1}$)$^{-1}$\,(g\,kg$^{-1}$)$^{-1}$ for water vapor, and mW\,m$^{-2}$\,sr$^{-1}$\,(cm$^{-1}$)$^{-1}$\,ppv$^{-1}$ for ozone. Panel b) draws the Jacobians respect to the surface Temperature}
    \label{fig:jacobian_comp_all}
\end{figure*}

We randomly selected 100 samples from the test set and computed the Jacobian with respect to water vapour, temperature, ozone at each atmospheric level (Fig.~\ref{fig:jacobian_comp}), as well as with respect to surface temperature (Fig.~\ref{fig:jacobian_ts}).

Figure~\ref{fig:jacobian_comp} shows that the network with attention closely reproduces the Jacobian of the $\sigma$-FORUM in both spectral position and vertical structure. The comparison with the model without attention, whose Jacobian is strongly damped, highlights the key role of the attention mechanism, particularly for ozone, whose sensitivity is correctly localized in the 1\,040~$cm^{-1}$ band, and for surface temperature, with the Jacobian matching the analytical one almost exactly across the atmospheric window (Fig.~\ref{fig:jacobian_ts}). Nevertheless, the ozone Jacobian exhibits spurious patterns, such as sensitivities in the lower troposphere outside the ozone band, which likely reflect correlations in the training data rather than actual physical sensitivity. For water vapor the model with attention is able to reconstruct the Jacobian in troposphere, but fails in the stratosphere. Among the strategy that can be adopt to face with these limitations could be addressed by fine-tuning the model on a dataset in which each variable is perturbed individually while all others are held constant \citep[see {\it e.g.}][]{deCillis2026} or with physical constraints in the training loss function containing the Jacobians themself \citep[see {\it e.g.}][]{Li2024AllSkyMW}.

\begin{figure*}
    \centering
    \includegraphics[width=1\linewidth]{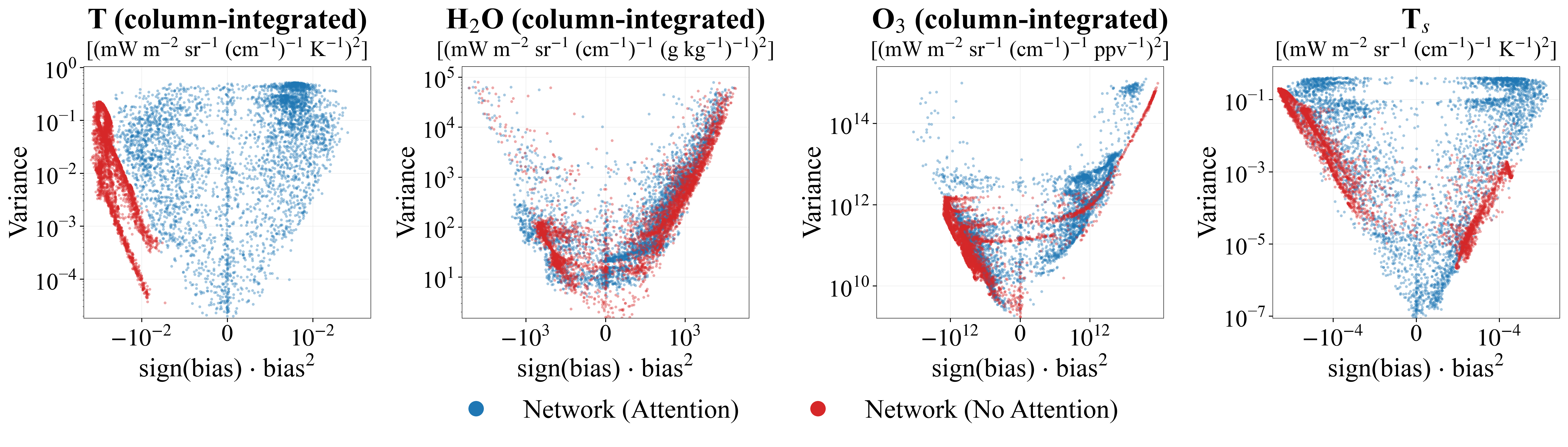}
    \caption{Bias-Variance decomposition of the Jacobian MSE over the 100 test samples. Each point is a spectral channel; the x-axis shows the signed squared bias, the y-axis the variance. Blue: network with attention; red: network without attention.}
    \label{fig:jacobian_metric}
\end{figure*}

In Fig.~\ref{fig:jacobian_metric} the Jacobian error ($J_{\rm net}-J_{\rm an}$) over the 100 samples is decomposed as 

\begin{equation}
\mathrm{MSE} = \mathrm{Bias}^2 + \mathrm{Variance}
\label{eq:mse_decomposition}
\end{equation}

for each spectral channel. Since the vertical pattern is quite similar for models with attention and the physical one (Fig.~\ref{fig:jacobian_comp}), the Jacobian errors are aggregated by summing along the vertical coordinate to facilitate visualization for both neural networks in the subspace of~\ref{eq:mse_decomposition}. Without attention, the error is mainly systematic (red points are manly located far from the mid vertical axis): for temperature and surface temperature the points form compact bands, indicating a bias concentrated in a coherent structure, which instead attention redistributes across the spectral channels, bringing the Jacobian closer to the truth. For water vapour the two networks largely overlap, with variance growing with the magnitude of the bias. For ozone, the network without attention shows a more compact distribution, with positive bias in the channels of the ozone absorption band and negative bias in the remaining ones (see also Tab.~\ref{tab:spectral_bands}).

\subsection{Looking beyond the Jacobian: high-order sensitivity}

The Jacobian analysis of Sect.~4.2 prompts the broader question about the extent to which the model captures the physics underlying the data.
The network was trained solely to reconstruct the radiance spectrum without being explicitly informed about the analytical sensitivity that the radiance has to the input variables. This makes the good skill in reproducing the true Jacobian particularly interesting. The chosen BiLSTM architecture has proven capable not only of identifying physically consistent relationships (see {\it e.g.}\ \citet{Hafner2025}), but also, as shown in this work with the attention mechanism, of capturing, at least qualitatively, the first-order response of the radiance to perturbations of the atmospheric state; a prerequisite for its use in applications such as retrievals and DA. The Jacobian, however, only represents the linear term of a Taylor expansion of the network output around a given input state. It describes the response to infinitesimal perturbations, but it do not provides information about how the network behaves when non-linear effects and interactions between input variables ({\it e.g.}\ between temperature and water vapour) become relevant. Probing these higher-order contributions requires an attribution method that accounts for the full non-linear dependence of the output on its inputs.

A possible way to perform a nonlinear sensitivity analysis is represented by the Shapley Values (SV). Shapley Values originate in cooperative game theory \citep{shapley1953value}, where they provide a fair way of distributing the total payoff of a game among the players that contributed to it. In the context of machine learning, the ``players'' are the input features and the ``payoff'' is the prediction of the model. They were introduced in machine learning by \cite{lundberg2017unified}, in order to define an useful method to explain deep learning model. \cite{Hafner2025} have already used it to interpret the heating rates predicted by a data-driven emulator of the ICON radiation scheme, while \cite{higgs2026hybrid} used them to evaluate the relative contribution of ocean biogeochemistry variables in hybrid ML-DA methods. For a model that is linear in its inputs, the SV of each feature reduces to the corresponding Jacobian element multiplied by the departure of that feature from the reference state. In contrast, for a non-linear model, the SV of each feature additionally includes its share of the higher-order and interaction effects, thus that the attribution is robust even for (up to some) finite departures from the reference state and not only for infinitesimal perturbations as it is for Jacobian-based evaluation. Along this line,  \cite{sundararajan2020shapley} showed that SVs can be extended to the Shapley--Taylor interaction index, which establishes a formal analogy with the Taylor series and assigns explicit attributions to interaction terms up to a chosen order. 

\begin{figure*}
    \centering
    \begin{subfigure}{0.75\linewidth}
        \captionsetup{position=above,justification=raggedright, skip=0pt, margin=10pt, singlelinecheck=false}
        \centering
        \caption{}
        \includegraphics[width=\linewidth]{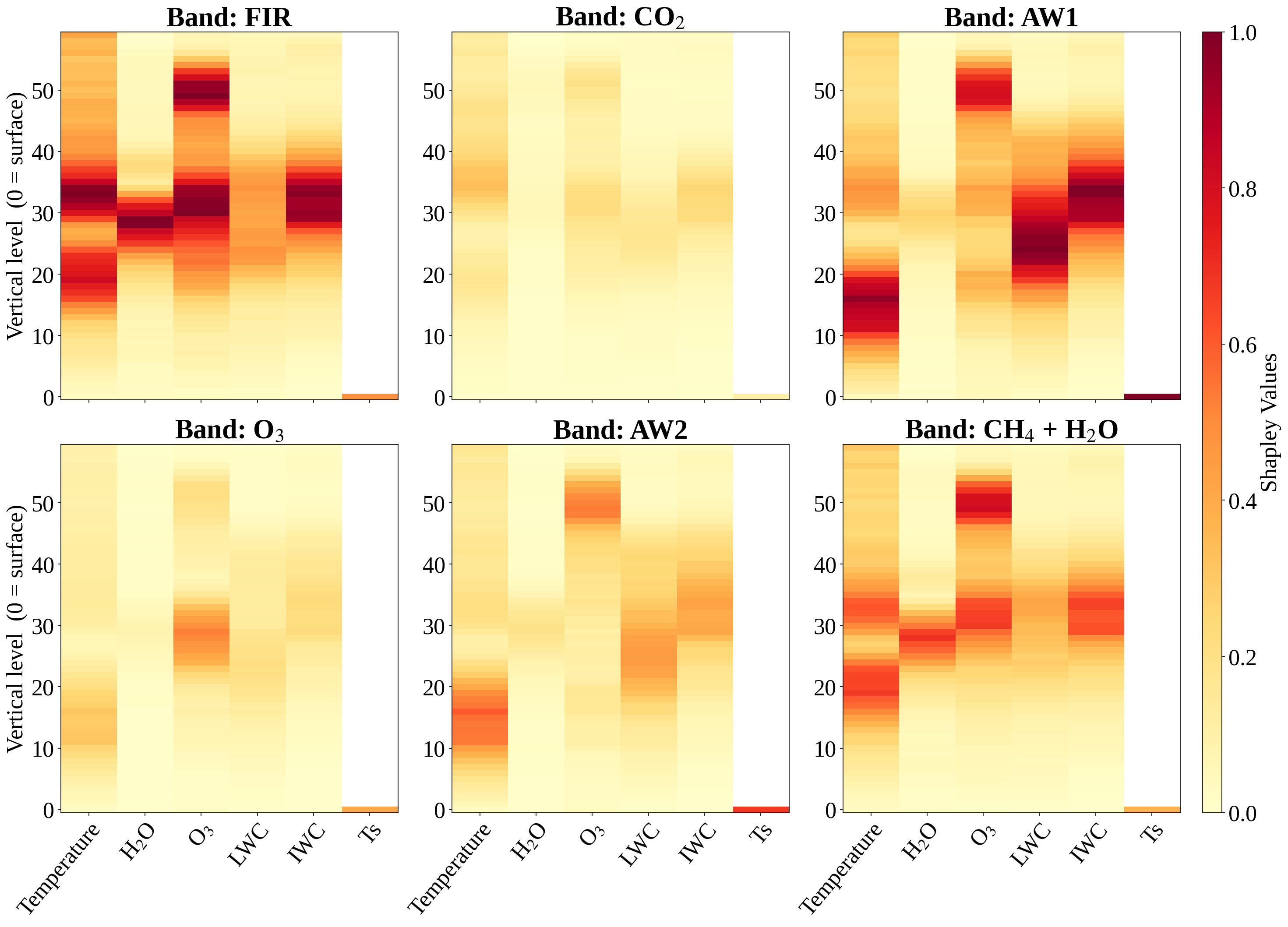}
        \label{fig:sv_heatmap}
    \end{subfigure}

    \vspace{0.5em}

    \begin{subfigure}{0.75\linewidth}
        \captionsetup{position=above,justification=raggedright, skip=0pt, margin=10pt, singlelinecheck=false}
        \centering
        \caption{}
        \includegraphics[width=\linewidth]{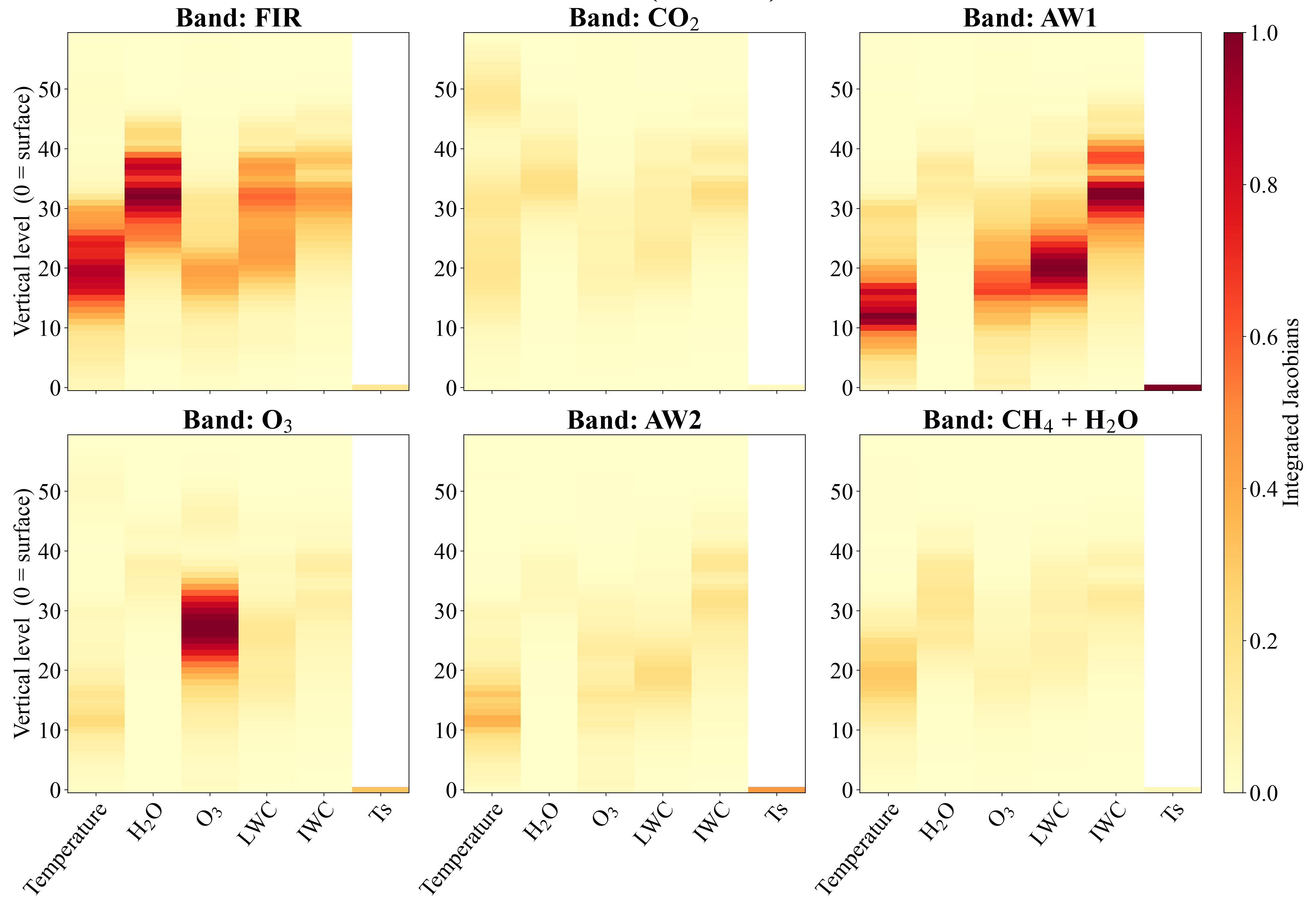}
        \label{fig:integrated_jacobians}
    \end{subfigure}

    \caption{Comparison between the spectrally integrated vertical profiles of shapley values (a) and Jacobians (b). These values were averaged over the selected subset, integrated across each spectral band, and finally normalized by their maximum value.}
    \label{fig:integrated_jac-sv}
\end{figure*}

Here we use the classical SVs, that aggregate these higher-order contributions into a single attribution per feature. They therefore complement the Jacobian analysis by extending it beyond the linear approximation, while keeping the attribution in the same feature space. Shapley values are computed for the same 100 samples used in the Jacobian analysis of the previous Sect.~4.2. Their absolute values are then averaged over the samples and integrated across each of the spectral bands defined in Tab.~\ref{tab:spectral_bands}. The resulting vertical profiles, normalised to their maximum, are shown in Fig.~\ref{fig:sv_heatmap}. The same procedure is applied to the Jacobians and the results are displayed in Fig.~\ref{fig:integrated_jacobians}. At a first sight, the two maps in Fig.~\ref{fig:integrated_jac-sv} reveals remarkably similar vertical structures for the two methods: in both cases the
sensitivity in the FIR and AW1 bands is dominated by water vapour and temperature in the lower and middle troposphere, while the cloud contributions
(Liquid Water Content - LWC, and Ice Water Content - IWC) are confined to the levels where cloud particles are present. Instead, the CO$_2$ band shows a weak and rather uniform response across features and levels.

Nonetheless, a closer inspect of Fig.~\ref{fig:integrated_jac-sv} reveals some key discrepancies. The integrated SVs
displays sharp sensitivities to stratospheric ozone in several spectral bands, which instead
is much weaker and more vertically spread in the integrated Jacobians.
Also, the SVs attribute a non-negligible contribution to temperature at almost all levels and in nearly all bands, whereas in the
Jacobian its impact is mostly limited to the lower troposphere for AW1, AW2 and the FIR bands. We conjecture that these differences are a consequence of the Jacobian representing a local, first-order linearisation
of the model around each sample, while SVs (approximating) account for the full
nonlinear response of the network, possibly including interactions between features.

\subsection{Computational skills}
%
\begin{table*}
\caption{Comparison of $\sigma$-FORUM and \namemodel{} complexity (in terms of number of channels and/or parameters) and computational cost. The last column reports the inference time per channel, normalised to that of $\sigma$-FORUM. Emulators were trained and tested on an NVIDIA RTX A4000 GPU with 16~GB VRAM.}
\centering
\begin{tabular}{l c c c c c}
    \hline
    \textbf{Model} & \textbf{N.}        & \textbf{N.}          & \textbf{Training} & \textbf{Inference}   & \textbf{Norm. inference} \\
                   & \textbf{channels}  & \textbf{parameters}  & \textbf{time}     & \textbf{time}        & \textbf{time per channel} \\
                   & (K)                & (millions)           & (h)               & (ms/profile)         & \\
    \hline
    $\sigma$-FORUM          & 269\,000 & --  & -- & $\sim$1000 & 1 \\
    \namemodel$_{K=4167}$   & 4\,167   & 1.7 & 10 & $\sim$0.3  & $1.9\times10^{-2}$ \\
    \namemodel$_{K=8}$      & 8        & 1.2 & 6  & $\sim$0.3  & 10.1 \\
    \hline
\end{tabular}
\label{tab:timing}
\end{table*}

Table~\ref{tab:timing} summarizes the computational cost of \namemodel, with either $K=8$ or full spectra reconstruction ($K=4\,167$), and $\sigma$-FORUM. The
full-spectrum \namemodel reproduces the entire $\sigma$-FORUM output
convolved at the FORUM resolution (4\,167 channels) in as short as
 ${\sim}0.3$~ms per profile. In order to compare models that compute a different number of channels, we define the normalized inference time per channel as
\begin{equation}
\tilde{t}_m = \frac{t_m / N_m}{t_{\sigma} / N_{\sigma}},
\label{eq:norm_time}
\end{equation}
where $t_m$ is the total inference time of model $m$, $N_m$ is the number of channels it computes, and $t_{\sigma}$ and $N_{\sigma}$ are the corresponding quantities for the physical model. By construction, $\tilde{t}_m = 1$ for $\sigma$-FORUM, and values below one indicate a faster per-channel computation. Considering this quantity (last column of Tab.~\ref{tab:timing}), the emulator is markedly faster than $\sigma$-FORUM, by about 52 times. 

The scaling of the computational cost against the size of the predicted spectrum (K), is deduced by looking at the $K=8$. Crucially, we trained this latter with the same architecture
and training protocol as per the full-spectrum em, but tasked to predicting only $K=8$ channels.
The comparison shows that the two emulators have the
same inference time (at the first digit), despite the 8-channel configuration predicting three orders of magnitude lesser channels than the
full-spectrum one. The independence of the computational cost on the spectrum size is, in our view, a direct consequence of emulator's architecture: the size of the predicted spectrum's only affects the attention mechanism, whose impact on the overall computational cost is very small, while the latent space's is left unchanged. This result is very encouraging as it suggests that \namemodel tasked to predict the spectrum at the native high resolution (${\sim}$200k channels) shall not have an 
inference time much beyond what is reported here. We shall investigate this matter further in future studies.

\section{Conclusion}

We propose a novel strategy to build a Deep Learning-based infrared hyperspectral Radiative Transfer Model. The performance of the emulator, named \namemodel, here presented are connected to the new ESA Forum Sounding Instrument (FSI) that will be measuring FIR radiation and expected to become operational from 2028 \citep{Palchetti2020FORUM}. \namemodel reproduces the entire interferometer spectrum of $\sigma$-FORUM in all-sky and all-surface conditions, with an error consistent with the requirements of the satellite instrument (Fig.~\ref{fig:error_all}). Our main downstream area of applications is DA, a context whereby computational speed and accuracy, but also physical explainability and correct sensitivity, matter very much. With those needs and objectives in mind, we have then shaped the choice of the metrics to assess the performance of \namemodel. 

 Although this work focuses specifically on FORUM, the findings suggest that our approach could be extended to other instruments with a similarly broad spectral coverage and comparable physical processes. In particular, the loss function adopted here demonstrates the importance of including the SAM penalty term when reconstructing an entire spectrum (Figs.~\ref{fig:boxplot_per_spectrum}, \ref{fig:mse_gain}). Results also highlight the importance of including an attention layer in the network architecture and how much this is fundamental to improve the Jacobians estimation (Figs.~\ref{fig:jacobian_comp_all}, \ref{fig:jacobian_metric}). Overall,the proposed architecture appears as a promising reference for radiative-transfer emulation, yielding physically consistent local sensitivities without explicit Jacobian supervision during the training.

In terms of computational efficiency (Tab.~\ref{tab:timing}) results highlights the concrete benefits of this implementation: the emulator achieves an inference time approximately 52 times smaller than the reference model $\sigma$-FORUM, while relying on a relatively lightweight architecture, with only a few million trainable parameters and a training time of a few hours on a single GPU.

\subsection{Future work}

The promising results about the Jacobians obtained through automatic differentiation opens the way to the use of \namemodel as an observation operator in DA. After a fine investigation about the right strategy to reach a good quantitative reconstruction of Jacobians, a natural next step is the construction of the tangent-linear (TL) and adjoint (AD) versions of \namemodel, which are required by, {\it e.g.} 3D- and 4D-Var assimilation algorithms. Both operators comes as a by-product from the trained model: the TL corresponds to forward-mode differentiation (Jacobian--vector products), while the AD to reverse-mode differentiation (vector--Jacobian products, {\it i.e.}\ backpropagation), with a computational cost comparable to that of a single forward evaluation. This avoids the time-consuming and error-prone hand-coding of TL and AD versions of a physical RTM. Before operational use, the resulting operators will have to satisfy the standard consistency checks, namely the linearity test for the TL and the adjoint test for the AD \citep{Hatfield2021TangentLinearAdjointNN}.

Once these components are in place, \namemodel can be used to assimilate infrared radiances from hyperspectral sounders already in orbit \citep[see {\it e.g.}][]{grenzi2026enhancing}. Among the possible choice, we can mention IASI-NG \citep{Crevoisier2014IASING} and MTG-IRS \citep{Holmlund2021MTG}, whose high spatial resolution and low radiometric noise make it particularly valuable for data assimilation. Unlike FORUM, which observes in a single nadir geometry, the other sensors provide observations under different viewing geometries, with the satellite zenith angle varying across the observed Earth disk. This geometrical variability should be explicitly accounted for in \namemodel by including the viewing angle as an additional input to the radiative transfer emulator. This would allow the network to learn the dependence of the top-of-atmosphere radiances on the observation geometry, extending the approximation problem beyond the fixed-nadir configuration considered for FORUM. Moreover, the inclusion of the viewing angle as an additional feature of the atmospheric state representation could provide valuable information to the network, particularly when exploiting the low radiometric noise and high spatial resolution of MTG-IRS and IASI-NG. Accounting for these geometrical effects is therefore essential to ensure that the emulator accurately reproduces the radiative transfer under the different observational conditions encountered by these instruments, while potentially improving the retrieval of atmospheric properties through the exploitation of additional geometrical information.

\FloatBarrier

\section*{CRediT authorship contribution statement}

\textbf{Simone Raciti:} Conceptualization, Investigation, Formal Analysis, Methodology, Visualization, Writing -- original draft.
\textbf{Michele Martinazzo:} Investigation, Methodology.
\textbf{Giovanni De~Cillis:} Formal Analysis, Methodology.
\textbf{Alberto Ortolani:} Writing -- review and editing.
\textbf{Cristina Sgattoni:} Data curation.
\textbf{Stefano Della~Fera:} Data curation.
\textbf{Tiziano Maestri:} Writing -- review and editing.
\textbf{Guido Masiello:} Writing -- review and editing.
\textbf{Alberto Carrassi:} Conceptualization, Supervision.

\section*{Data Availability}
Data will be made available on request.

\section*{Acknowledgements}

S.R. and A.C. acknowledge support by the Italian Space Agency project MC-FORUM. A.C and G.D.C. acknowledge support as members of the Scale-Aware Sea Ice Project (SASIP) supported by Grant No.G-24-66154 of Schmidt  Sciences, LLC — a philanthropy that propels scientific knowledge and breakthroughs toward a thriving world.

\bibliographystyle{cas-model2-names}

\nocite{bishop2024deeplearning,Goodfellow2016,Wallace2006}
\bibliography{references}

\appendix 
\section{Angular Optimization: Spectral Angle Mapper}
\label{sec:appendix_a}
The MSE loss for a single sample (in case of dataset without noise) can be written in terms of the angle
$\theta$ between prediction and target,

\begin{equation}
    \mathcal{L}_{MSE} = |\mathbf{p} - \mathbf{t}|^2
= |\mathbf{p}|^2 + |\mathbf{t}|^2 - 2|\mathbf{p}||\mathbf{t}|\cos\theta.
\end{equation}

Parametrizing locally around the aligned configuration,
$|\mathbf{p}| = |\mathbf{t}| + \Delta r$ and $\theta = \Delta\theta$, a second-order
Taylor expansion around $(\Delta r, \Delta\theta) = (0,0)$ (where both first
derivatives and the mixed term vanish) gives
\begin{equation}
    \mathcal{L}_{MSE} \simeq \Delta r^2 + |\mathbf{t}|^2\,\Delta\theta^2 .
    \label{eq:mse-taylor}
\end{equation}
Near the optimum, the MSE thus decomposes into a radial and an angular
\emph{quadratic} term: both contributions to the gradient vanish linearly
with the error, which slows down convergence when $\theta \to 0$.

The SAM component is instead the angle itself,

\begin{equation}
    \mathcal{L}_{SAM} = \theta = \arccos\!\big(\frac{\mathbf{p}\cdot\mathbf{t}}{ |\mathbf{p}||\mathbf{t}|}),
\end{equation}

whose gradient with respect to $\mathbf{p}$ has constant magnitude
\begin{equation}
    \left|\frac{\partial \theta}{\partial \mathbf{p}}\right| = \frac{1}{|\mathbf{p}|},
    \label{eq:grad-theta}
\end{equation}
independent of $\theta$. To compare the two regimes, we generalize the
angular part of the loss as 

\begin{equation}
    \mathcal{L} = \theta^2 + \theta^\alpha,
\end{equation}

so that
by the chain rule and Eq.~\eqref{eq:grad-theta}
\begin{equation}
    \left|\frac{\partial \mathcal{L}}{\partial \mathbf{p}}\right|
    = \frac{\big|2\theta + \alpha\,\theta^{\alpha-1}\big|}{|\mathbf{p}|}.
\end{equation}
For $\alpha = 2$ (MSE-like) the gradient scales as $2|\theta|/|\mathbf{p}|$ and
vanishes as $\theta \to 0$; for $\alpha < 1$ it diverges in the same limit,
making training unstable. The case $\alpha = 1$ (SAM) is the intermediate
regime:
\begin{equation}
    \left|\frac{\partial \mathcal{L}}{\partial \mathbf{p}}\right|
    = \frac{2\theta + 1}{|\mathbf{p}|}
    \;\xrightarrow[\theta \to 0]{}\; \frac{1}{|\mathbf{p}|} \neq 0,
\end{equation}
i.e.\ the gradient stays finite and non-vanishing near alignment. The SAM
term therefore counteracts the vanishing angular gradient of the MSE
(Eq.~\eqref{eq:mse-taylor}) without introducing divergences, which motivates
the choice $\alpha = 1$.

\end{document}